\documentclass[12pt]{article}
\usepackage{amssymb,amsmath}
\usepackage{bm} 
\usepackage{booktabs} 
\usepackage{array}
\usepackage{latexsym}
\usepackage{graphicx}
\usepackage{color}
\usepackage{slashed}
\usepackage{datetime}
\usepackage[nosort]{cite}
\usepackage{verbatim}
\usepackage{enumerate}
\usepackage{chngpage} 
\allowdisplaybreaks
\usepackage{psfrag}
\usepackage{mathtools}
\usepackage{mciteplus}
\usepackage{dsfont}
\usepackage{multirow} 
\usepackage[T1]{fontenc} 

\usepackage[colorlinks=true,      linkcolor=blue,      urlcolor=blue,      
            filecolor=blue,      citecolor=blue,       pdfstartview=FitH,     
						pdfpagemode=UseNone,      bookmarksopen=true]{hyperref}  
\usepackage[all]{hypcap}     

\def\be{\begin{equation}}
\def\ee{\end{equation}}
\def\bal{\begin{align}}
\def\eal{\end{align}}

\def\({\left(}
\def\){\right)}
\def\[{\left[}
\def\]{\right]}

\definecolor{cardinal}{rgb}{0.6,0,0}
\definecolor{darkgreen}{rgb}{0,0.4,0}
\definecolor{golden}{rgb}{0.92, 0.7, 0}
\definecolor{midnight}{rgb}{0, 0, 0.5}
\definecolor{darkblue}{rgb}{0, 0, 0.7}
\definecolor{purple}{rgb}{0.5, 0, 0.5}

\usepackage{epsf}
\usepackage{cite}
\usepackage{fancyhdr}
\usepackage{bm}
\usepackage{enumerate} 

\usepackage{empheq} \empheqset{box=\fbox}
\usepackage[dvipsnames]{xcolor}

\numberwithin{equation}{section}  
\allowdisplaybreaks

\usepackage{graphicx}
\usepackage{tikz}
\usetikzlibrary{decorations.markings}
\tikzset{->-/.style={decoration={
			markings,
			mark=at position #1 with {\arrow{stealth}}},postaction={decorate}}}
\usepackage{adjustbox}
\usepackage{pgfplots}
\pgfplotsset{compat=1.11}
\usepgfplotslibrary{fillbetween}
\usetikzlibrary{intersections}
\usetikzlibrary{patterns}

\pgfdeclarelayer{bg}
\pgfsetlayers{bg,main}

\begin{document}


\begin{flushright}
%

\end{flushright}

\vspace{3mm}

\begin{center}

{\huge {\bf Fuzzballs and ensemble inequivalence}}

\vspace{14mm}

{\large
\textsc{Vladan \DJ uki\'c$\,^a$, Yixuan Li$\,^b$}}
\vspace{12mm}

\textit{$^a$    Institute of Physics Belgrade, University of Belgrade, 11080 Belgrade, Serbia}\\
\vspace{0.5em}
\textit{$^b$	Institute for Theoretical Physics, University of Amsterdam, 1090 GL Amsterdam, The Netherlands} 
\medskip

\vspace{4mm} 
%

{\footnotesize\upshape\ttfamily djukic@ipb.ac.rs , y.li10@uva.nl} \\
\vspace{13mm}
 

\end{center}

\begin{adjustwidth}{10mm}{10mm} 

\begin{abstract}
\vspace{1mm}
\noindent

We study the quantum-mechanical description of fuzzball geometries in terms of coherent states, both in the canonical and in the microcanonical ensemble. We establish a sufficient criterion for ensemble equivalence in the large-$N$ limit and show that its validity depends on the locus in the moduli space of geometries. 
We compute the Shannon entropy of Lunin–Mathur geometries in the canonical and microcanonical ensembles, and identify the statistical ensemble of geometries that reproduces the two-charge entropy associated with these degrees of freedom. 
This ensemble is described by a thermal density matrix, whose associated probability measure on the space of curves differs substantially from the uniform Liouville measure. In particular, the two measures lead to different notions of typicality and, consequently, to different conclusions regarding ensemble equivalence. We discuss the implications of this mismatch for the classical description and the coarse-graining of black-hole microstates.

\end{abstract}
\end{adjustwidth}

\thispagestyle{empty}
\clearpage



\baselineskip=14.5pt
\parskip=3pt

\tableofcontents

\baselineskip=15pt
\parskip=3pt

\clearpage

\section{Introduction}

Black holes are thermodynamic systems, and, as such, they are expected to admit a microscopic description in terms of underlying microstates. One of the major achievements of string theory has been to provide a concrete realisation of this picture. Indeed, for certain classes of black holes, it was shown shown that at weak gravitational coupling, the black hole is described as a bound state of strings and D-branes; and the number of such bound states can be explicitely counted. Remarkably, the resulting microscopic entropy reproduces, at leading order, the Bekenstein-Hawking entropy, given by the area of the black-hole horizon \cite{Sen:1995in,Strominger:1996sh}.

The above description, at weak coupling, is a quantum-mechanical one, in which the microscopic degeneracy is given by the dimension of the Hilbert space \cite{Strominger:1996sh,Dijkgraaf:1996cv,Maldacena:1997de}.
However, beyond counting the microstates, one would also like to understand what they look like, and whether they admit a classical description. Consider, for instance, a gas in a room: its macroscopic description arises from the coarse-graining over microscopic configurations, each specified by the positions and momenta of the individual molecules, and hence specified by a point in the classical phase space. The corresponding quantum-mechanical description can be recovered by quantising this phase space, which, heuristically, amounts to dividing it into elementary cells in accordance with the Heisenberg uncertainty principle.  In the case of black holes, the classical black-hole solution plays the role of the macroscopic thermodynamic system. What remains to be understood is the nature of the microscopic degrees of freedom, and how these degrees of freedom organise into a classical phase space whose quantisation accounts for the microscopic degeneracy of the black hole. 

String theory offers a natural starting point for addressing this question. In the D-brane description, the classical black-hole solution can be understood as the gravitational backreaction of a system of D-branes, localised at a point in the non-compact spatial dimensions and uniformly smeared (\textit{i.e.} delocalised) along the relevant compact dimensions. The \textit{Fuzzball proposal} \cite{Mathur:2005zp,Bena:2007kg,Skenderis:2008qn,Bena:2022rna} suggests that individual black-hole microstates may be described by deformations of this D-brane configuration. Without entering into the precise condition that such deformations must satisfy \cite{Bena:2011uw,Bena:2022wpl,Li:2023jxb,Eckardt:2023nmn,Dulac:2025jfx}, the underlying idea is that the spatial configurations of the D-branes, both in the compact and in the non-compact dimensions, may encode microscopic information that is absent from the classical black-hole solution. The latter is then understood as a coarse-grained description in which this information has been lost. 

The first explicit realisation of this idea was provided by Lunin and Mathur \cite{Lunin:2001fv,Lunin:2001jy}, who constructed a family of geometries describing microstates of the two-charge system (see \cite{Lunin:2002iz,Taylor:2005db} for subsequent extensions). The microscopic counting of states in this system goes back to \cite{Sen:1995in} and yields an entropy $2\pi\sqrt{2N_1N_5}$. On the gravity side, the corresponding classical black-hole solution has a vanishing horizon area, and a non-vanishing entropy is recovered upon the inclusion of higher-derivative corrections \cite{Sen:2004dp,Hubeny:2004ji,Dabholkar:2004dq,Dabholkar:2004yr}.

The Lunin–Mathur geometries can be understood as the gravitational backreaction of deformations of the underlying brane system in the non-compact spatial dimensions. More concretely, they are solutions to the equations of ten-dimensional supergravity, whose explicit form is given in \eqref{lunin-mathur_supergravity}. For the present discussion, the essential feature of these geometries is that they are parametrised by a closed curve, $\vec{F}(v)$, in $\mathbb{R}^4$. As such, the degrees of freedom characterising the geometries are encoded in the shape of the curve. Moreover, the D1- and D5-brane charges impose a single constraint on the curve, fixing its classical oscillation number to $N_{\rm cl}=N_1N_5$.

The space of Lunin–Mathur curves thus provides a classical phase space, in which each point represents a particular supergravity solution. The symplectic form on this phase space was directly derived from supergravity in \cite{Rychkov:2005ji}. From there, the phase-space quantisation yields a collection of independent harmonic oscillators (one for each Fourier mode of the curve and each transverse direction), whose state counting reproduces the two-charge entropy \cite{Rychkov:2005ji,Taylor:2005db}. From a quantum-mechanical perspective, the natural candidates for describing individual Lunin–Mathur geometries are then \textit{coherent states} of these oscillators \cite{Kanitscheider:2006zf,Kanitscheider:2007wq,Alday:2006nd,Balasubramanian:2008da} which minimise the Heisenberg uncertainty relations.

As an analogy, the classical theory of electromagnetism describes a monochromatic plane wave by an amplitude and a phase: $\vec{E}(t)=\vec{E}_0 e^{i\varphi(t)}$. The quantum theory, on the other hand, is described by annihilation and creation operators, $\hat{a}$ and $\hat{a}^\dagger$, and a Fock space, spanned by $|k\rangle=\frac{1}{\sqrt{k!}}\left(\hat{a}^{\dagger}\right)^{k}|0\rangle$; in the quantum world, the classical wave describing a laser is associated with a coherent state \cite{Glauber:1963tx}
\begin{equation} \label{coherent-state_laser}
    | E_0 e^{i\varphi} ) \equiv | \alpha ) = e^{-|\alpha|^{2} / 2} \exp \left( \alpha \hat{a}^{\dagger} \right) |0\rangle
    = e^{-|\alpha|^{2} / 2} \sum_{k} \frac{\alpha^{k}}{\sqrt{k!}}|k\rangle \,.
\end{equation}

As we will see in Section \ref{sec:2-coherent_states_and_ensembles}, a Lunin-Mathur curve, as a coherent state with minimal Heisenberg uncertainty in the phase space, is analogous to a collection of lasers with infinitely many different colours, one for each Fourier mode of the curve. The classical energy of that laser collection is fixed: it is $N_{\rm cl} = N_1N_5$. One has \textit{a priori} two choices to describe our `collection of lasers':
\begin{itemize}
\itemsep0em 
    \item The classical energy is associated with an average quantum energy, which inherently fluctuates. This description corresponds to that of a \textit{Glauber coherent state}, in the canonical ensemble.
    \item The energy computed in the quantum theory does not fluctuate, and is exactly fixed by the classical energy. This situation is described by \textit{projected coherent states}, in the microcanonical ensemble. 
\end{itemize}

In this paper, we will show that the two descriptions, canonical and microcanonical, are generically \textit{not} equivalent, and that the question of ensemble equivalence depends on the position of a Lunin-Mathur curve in the phase space. 
This has an important consequence for black-hole physics: One would not obtain the same solution whether one performs the coarse-graining of the microscopic degrees of freedom in the canonical ensemble \cite{Alday:2006nd,Balasubramanian:2008da}, or in the microcanonical one.

The remaining of the paper is organised as follows.
In Section \ref{sec:2-coherent_states_and_ensembles}, we define the Glauber and the projected coherent states associated with a Lunin-Mathur curve, and determine a criterion on shape of the curves so that the two descriptions agree at large $N_{\rm cl}$.
In Section \ref{sec:3-Shannon_entropy_coherent_states}, we compute the Shannon entropy of a coherent state, determine the solution that maximise it, and identify the ensemble of geometries that carries the full two-charge entropy.
In Section \ref{sec:4-entropy_typicality_vs_phase-space}, we compare that ensemble with the uniform measure on the space of curves. We show that the two measures exhibit different properties. Finally, we conclude in Section \ref{sec:5_disc} on the origin of this mismatch. Appendix \ref{appx:calculation-temperature} collects the details of the entropy maximisation and Appendix \ref{appx:proj} those of the projection onto the microcanonical Hilbert space.

\section{Coherent states and thermodynamic ensembles}
\label{sec:2-coherent_states_and_ensembles}

Lunin-Mathur geometries are microstate geometries of the two-charge system in the D1-D5 duality frame. The space-time has the topology of $\mathbb{R}^{4,1}\times\mathbf{S}^1 \times \mathbf{T}^4$; let $\vec{x}$, $y$ and $\vec{z}$ coordinates on $\mathbb{R}^{4}$, $\mathbf{S}^1$ and $\mathbf{T}^4$, respectively. A Lunin-Mathur geometry is a solution of ten-dimensional Type-IIB supergravity whose metric, dilaton and RR two-form are \cite{Lunin:2001fv,Lunin:2001jy}
\begin{subequations} \label{lunin-mathur_supergravity}
\begin{align}
ds^{2}  &= e^{-\Phi/2}ds_{\text{string}}^{2}\,,\\
ds_{\text{string}}^{2}  &=\frac{1}{\sqrt{f_{1}f_{5}}}\left[  -(dt+A)^{2}
+(dy+B)^{2}\right]  +\sqrt{f_{1}f_{5}}\,d\vec{x}^{2}+\sqrt{f_{1}/f_{5}}
\,d\vec{z}^{2} \,,\\
e^{2\Phi}  &=f_{1}/f_{5}\,,\\
C_2  &=\frac{1}{f_{1}}\left(  dt+A\right)  \wedge\left(  dy+B\right) +\mathcal{C} \,. 
\end{align}
\end{subequations} 
The fields $A$, $B$ and $\mathcal{C}$ are defined through $dB  \equiv \ast_{4}dA$ and $d\mathcal{C}=-\ast_{4}df_{5}$. The form of the harmonic functions are completely characterised by a closed curve, $\vec{F}(v)$, in $\mathbb{R}^4$:
\begin{subequations} 
\begin{align}
f_{5}  &=1+\frac{Q_{5}}{L}\int_{0}^{L}\frac{dv}{|\vec{x}-\vec{F}(v)|^{2}}\,,\\
f_{1}  &=1+\frac{Q_{5}}{L}\int_{0}^{L}\frac{|\vec{F}'(v)|^{2} dv}{|\vec{x}-\vec{F}(v)|^{2}}\,,\\
A  &=\frac{Q_{5}}{L}\int_{0}^{L}\frac{F_{i}(v)\,dv}{|\vec{x}%
-\vec{F}(v)|^{2}}\,dx^{i}\,.
\end{align}
\end{subequations} 

Each Lunin-Mathur curve $F^I(v)$ ($I = 1, \dots, 4$), taken dimensionless, can be written in terms of its Fourier coefficients, $\alpha_n^I$ and $\overline\alpha^I_n$:
\begin{equation} \label{fourier_decomp}
F^{I}(v)=\sum_{n>0} \frac{1}{\sqrt{n}}\left(\alpha_{n}^{I} e^{-i n v}+\overline\alpha_{n}^{I} e^{i n v}\right) \,.
\end{equation}
Fixing the D1- and D5-brane charges of the supergravity solution imposes a constraint on the Fourier coefficients:
\begin{equation} \label{LM_constr}
\int_{0}^{1}\left|\vec{F}^{\prime}(v)\right|^{2} d v
= \sum_{n, I} n  \left|\alpha_n^I\right|^{2}
=N_{\rm cl} \,,
\end{equation}
where $N_{\rm cl}=N_1N_5$ is the product of the number of D1- and D5-brane charges, measured from the `classical', supergravity theory.

One can promote the Fourier coefficients to creation and annihilation operators, $\hat a_n^I$ and ${\hat{a}}_n^{I\,\dagger}$, and subsequently define the (single-mode) Fock basis
\begin{equation} 
    |\mu_{n,I}\rangle=\frac{1}{\sqrt{\mu_{n,I}!}}\left({\hat{a}}_n^{I\,\dagger}\right)^{\mu_{n,I}}|0\rangle \,.
\end{equation}
Now, collecting all the independent oscillators together, the full second-quantised Fock basis is 
\begin{equation} \label{LM_fockbasis}
    |\{\mu_{n,I}\}\rangle \equiv|\{\mu\}\rangle = \bigotimes_{n,I} |\mu_{n,I}\rangle
    = \prod_{n,I} \frac{1}{\sqrt{\mu_{n,I}!}}\left({\hat{a}}_n^{I\,\dagger}\right)^{\mu_{n,I}}|0\rangle  \,.
\end{equation}
The Fock states \eqref{LM_fockbasis} are orthonormal, that is to say $\langle \{\mu\}|\{\nu\}\rangle = \prod_{n,I}\delta_{\mu_{n,I},~\nu_{n,I}}$. Moreover, the oscillators $\hat{a}^I_n$ are assumed to be independent of one another, even at finite $N$ \cite{Kanitscheider:2006zf}. 

Each individual Fourier mode carries an energy $n$, and so the Fock state $|\{\mu_{n, I}\}\rangle$ carries 
\begin{equation}
N = \sum_{n,I} n \, \mu_{n,I} 
\end{equation}
worth of energy. In other words, a Fock state is an eigenvector of the `energy level' operator, $\hat{N}$:
\begin{equation}
\hat N = \sum_{n,I}n \; \hat a_n^{I \,\dagger} \hat a_n^I \,, \qquad
\hat N |\{\mu\}\rangle = N |\{ \mu \} \rangle \,.
\end{equation}
As such, the second-quantised Hilbert space can be split into different energy levels:
\begin{equation}
    \mathcal{H} = \bigoplus_{N\geq 0} \mathcal H_N \,.
\end{equation}

As explained in the Introduction, there are two ways to define coherent states, and they are \textit{a priori} not equivalent. 
One can either define the notion of coherent states on the Hilbert space $\mathcal{H}$, or on the Hilbert space $\mathcal{H}_N$. In other words, the total energy level, $N$, can be either fixed on average or fixed exactly.
By analogy with statistical mechanics, the first situation corresponds to working in the \emph{canonical ensemble}, and the second to the \emph{microcanonical ensemble}. 
In remainder of this section, we define both notions of coherent states, and then we characterise the curves for which the two descriptions agree at large $N$.

\subsection{Coherent states in the canonical ensemble}

The quantum state associated with the curve $F^I(v)$ is the coherent state that is made of its individual Fourier coefficients $\alpha_n^I$ \cite{Kanitscheider:2006zf}:
\begin{equation} \label{LM_coherent}
    | F^{I}) \equiv
    |\{\alpha_{n}^{I}\}) \equiv |\{\alpha\})= \bigotimes_{n, I} | \alpha_{n}^{I}) \,,
\end{equation}
where each $|\alpha^I_n)$ is the coherent state of a single oscillator $\hat{a}^I_n$ as in \eqref{coherent-state_laser}, and satisfies 
\begin{equation}
  \hat{a}^I_n \, |\alpha^I_n) = \alpha^I_n \, |\alpha^I_n) \,.
\end{equation}
As such, at fixed $(n,I)$, each individual $|\alpha^I_n)$ can be written in its Fock basis as
\begin{equation}
|\alpha^I_n)=e^{-|\alpha^I_n|^{2} / 2} \sum_{\mu_{n,I}\geq 0} \frac{(\alpha^I_n)^{\mu_{n,I}}}{\sqrt{\mu_{n,I}!}}|\mu_{n,I}\rangle \,.
\end{equation}

\begin{figure}[h]
    \centering
    \includegraphics[width=1\linewidth]{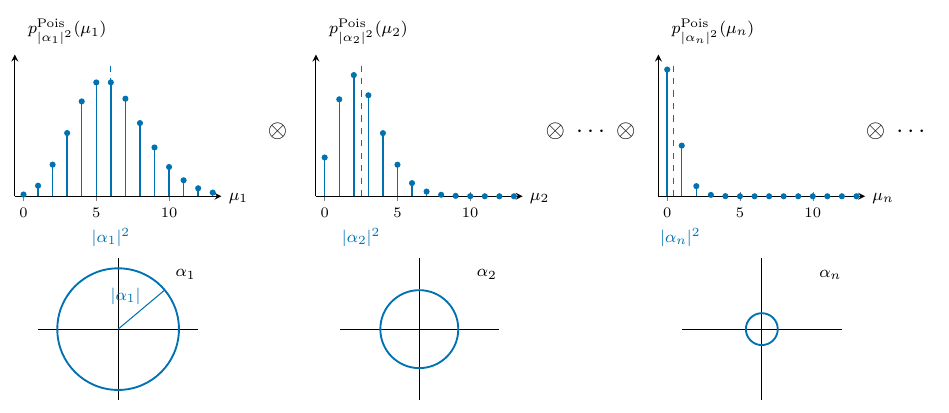}
    \caption{A Glauber coherent state in the Fock basis. Each mode contributes a Poisson distribution for its occupation number, with mean $|\alpha_n|^2$ (dashed). The distribution depends on the radius $|\alpha_n|$ but not on the phase of $\alpha_n$. The values of the mean are illustrative of the decreasing behaviour \eqref{decrease_alpha_n}; the flavour indices, $I=1, \dots, 4$, are omitted.}
    \label{fig:poisson_alphadecay}
\end{figure}

Since the (complex) coefficient $\alpha^I_n$ is fixed, this means that statistically, the occupation number $\mu_{n,I}$ follows a Poisson distribution, $p^{\rm Pois}_{|\alpha_n^I|^2}(\mu_{n,I})$, where
\begin{equation}
    p^{\rm Pois}_\lambda(k) \equiv e^{-\lambda} \frac{\lambda^k}{k!} \,.
\end{equation}
In particular, the mean and variance of the distribution are
\begin{equation}
\langle \mu_{n,I}\rangle = |\alpha^I_n|^2  \,, \qquad 
\mathrm{Var}(\mu_{n,I}) = |\alpha^I_n|^2  \,.
\end{equation}
Since the coefficients satisfy the classical constraint \eqref{LM_constr}, the sequence $|\alpha^I_n|$ must decrease at a rate
\begin{equation} \label{decrease_alpha_n}
    |\alpha^I_n|= o\left(\frac{1}{n}\right) \,.
\end{equation}
When the coherent state \eqref{LM_coherent} is defined in the Hilbert space $\mathcal{H}=\bigoplus \mathcal{H}_N$, we call it a \textit{Glauber coherent state}. We schematically represent in Fig. \ref{fig:poisson_alphadecay} how a Glauber coherent state spreads in the Fock space. To continue with the analogy with lasers: while a single coherent state $| \alpha_{n}^{I})$ is analogous to a laser of a certain frequency $n$, the Glauber coherent state \eqref{LM_coherent} is an infinite collection of lasers at different frequencies.

More precisely, the Glauber coherent state is written in the Fock basis as
\begin{subequations}
\begin{align}
|F^{I}) = \bigotimes_{n, I} | \alpha_{n}^{I})
&= e^{-\frac12\sum|\alpha^I_n|^{2}} \prod_{n, I} \exp \left( \alpha_n^I {\hat{a}}_n^{I\,\dagger}\right)|0\rangle \\
&= e^{-\frac12\sum|\alpha^I_n|^{2}} \bigotimes_{n, I} \sum_{\mu_{n,I}\geq 0} \frac{(\alpha_n^I)^{\mu_{n, I}}}{\sqrt{\mu_{n, I}!}}\left|\mu_{n, I}\right\rangle \\
\label{LM_cohstate}
&=e^{-\frac12\sum|\alpha^I_n|^{2}} \sum_{\{\mu_{n, I}\}} \left( \prod_{n, I} \frac{(\alpha_n^I)^{\mu_{n, I}}}{\sqrt{\mu_{n, I}!}} \right) \left|\{\mu_{n, I}\}\right\rangle\,.
\end{align}
\end{subequations}
Here, the sum $\sum_{\{\mu_{n, I}\}}$ runs over unconstrained sets of $\mu_{n, I}$'s, so that the Fock basis spans the Hilbert space $\mathcal{H}$. When one further imposes that the Fock states satisfy $\sum_{n,I} n \mu_{n, I} = N$, we would be within $\mathcal{H}_N$.

\paragraph{Fuzzball polygamy.}

In the canonical Hilbert space, $\mathcal{H}$, there is no way of guaranteeing that the energy level $N$ of a Fock state matches the total energy of the classical curve, $N_{\rm cl} = \sum_{n, I} n \left|\alpha_n^I\right|^{2}$.
However, on average,
\begin{equation}
\langle \hat{N} \rangle = \sum_{n,I} n \, \langle\mu_{n,I} \rangle
= \sum_{n, I} n \left|\alpha_n^I\right|^{2} = N_{\rm cl} \,.
\end{equation}

The Glauber coherent state is therefore a superposition of microstates of \textit{different} black holes, with different values of $N_1N_5$, since these microstates have different total oscillation numbers $N=N_{\rm osc}$. We call this phenomenon \emph{fuzzball polygamy}: a single geometry, as a Glauber coherent state, is shared between many black holes, and cannot be regarded as a microstate of any one of them. We refer to the unconstrained sum in \eqref{LM_cohstate} as the polygamous scheme, and to the restriction to Fock states with $\sum_{n,I}n \, \mu_{n,I} =N$ as the monogamous one. ``Polygamy/monogamy'' denote the same notions as ``canonical/microcanonical'', and we will use both pairs of terms interchangeably; but we would like to introduce the terms ``polygamy/monogamy'' here because, as we will see in Section \ref{sec:3-Shannon_entropy_coherent_states}, the `temperature' of the canonical ensemble varies along the moduli space, instead of being constant. 

Another important point to raise is that while the coefficients $\alpha_n^I$ have been chosen so that $\langle \hat{N} \rangle = \sum_{n, I} n \left|\alpha_n^I\right|^{2}$ converges, the higher moments do not necessarily converge. Indeed, using that the variance of a single oscillator $\hat{a}^I_n$ is $\mathrm{Var}(\mu_{n,I})=|\alpha_n^I|^{2}$ and that the oscillators are independent, the variance of the quantum oscillation number is
\begin{equation}
\mathrm{Var}( \hat{N} )  = \sum_{n,I} n^2 \, \mathrm{Var} \left( \mu_{n,I} \right)
= \sum_{n, I} n^2 \left|\alpha_n^I\right|^{2} \,.
\end{equation}
The condition for the variance to converge is that $|\alpha_n^I| = o(\frac{1}{n^{3/2}})$. Therefore, for any sequence
\begin{equation} \label{sequence_not_equiv_example}
    |\alpha_n^I| \sim \frac{c}{n^{p}} \qquad  \text{with} \qquad 1 <p \leq 3/2 \,,
\end{equation}
the energy level $\hat N$ has a well-defined mean, but with an infinite variance. We will come back to this later in Section \ref{ssec:ensemble_inequivalence_parameter_space}.

\subsection{Projected coherent states: the microcanonical description
}

A state that satisfies the quantum constraint $\hat N=N$ exactly is obtained by projecting the coherent state \eqref{LM_cohstate} onto the subspace $\mathcal H_N$ spanned by the Fock states with $\sum_{n,I} n \, \mu_{n,I} = N$. We denote by $\mathbb P_N$ the projector onto $\mathcal H_N$, and define
\begin{equation} 
    \mathcal P_N = (F|\mathbb P_N |F) = \sum_{\{ \mu\}:\sum n \mu = N} p_{\{\alpha\}}(\{ \mu\})
\end{equation}
to be the probability that the coherent state has total energy level $N$, where $p_{\{\alpha\}}(\{ \mu\}) = | \langle \{\mu\}|\{\alpha\} )|^2$. The projected coherent state is
\begin{equation} \label{LM_cohstateN}
    |F;N) = \frac{e^{-\tfrac12 \sum |\alpha_n^I|^2}}{\sqrt{\mathcal P_N}} \sum_{\{\mu \}: \sum n \mu =N} \prod_{n,I} \frac{\left( \alpha_n^I \right)^{\mu_{n,I}}}{\sqrt{\mu_{n,I!}}} | \{\mu\} \rangle \,.
\end{equation}
This is the ``monogamous'' fuzzball coherent state: $|F;N)$ is a superposition of microstates belonging to a single Hilbert space $\mathcal{H}_N$, and it is the state associated with the classical curve in \cite{Alday:2006nd,Balasubramanian:2008da}. We call \eqref{LM_cohstate} the coherent state in the canonical ensemble and \eqref{LM_cohstateN} the coherent state in the microcanonical ensemble.

There is a structural reason why the \textit{projected coherent state} \eqref{LM_cohstateN} is the correct physical notion that matches the Lunin-Mathur (LM) geometries. Classically, a constant shift of the parameter along the LM curve, $F(v) \to F(v- \theta)$, does \emph{not} change the geometry, since the supergravity solution depends on the curve only through integrals over $v$. On the Fourier coefficients, the shift acts as
\begin{equation} \label{LM_coeffsets}
    \{ \alpha_n^I \} \; \to \; \{ e^{in \theta}\alpha_n^I \}\,,
\end{equation}
and it is generated by $\hat N = \sum_{n,I} n \, \hat a_n^{I^\dagger} \hat a_n^I$, since $e^{i \theta \hat N} \, \hat a_n^{I^\dagger} \, e^{-i \theta \hat N} = e^{in \theta}\, \hat a_n^{I^\dagger}$. This shift is the gauge transformation associated with the first-class constraint $\hat N = N$ \cite{Alday:2006nd}. Since two sets of coefficients related by \eqref{LM_coeffsets} describe the same geometry, we should \emph{require} that the corresponding quantum state be the same up to a phase: for every angle $\theta$ there should exist a phase $\psi$ such that
\begin{equation} \label{requirement_coh_state_phase}
    |F(v- \theta) ) = e^{i \psi}|F(v)) \,.
\end{equation}
For the projected state this condition is satisfied. One can indeed easily check that every term in \eqref{LM_cohstateN} is multiplied by $\prod_{n,I} e^{i n \theta\, \mu_{n,I}} = e^{i \theta\, \sum_{n,I} n \mu_{n,I}} = e^{i \theta N}$, and hence
\begin{equation}
    |F(v-\theta);N) = e^{i N \theta} |F(v);N)\,.
\end{equation}
For the Glauber (unprojected) coherent state the condition \eqref{requirement_coh_state_phase} is not generically satisfied. Indeed, decomposing
\begin{equation} \label{eq:glaubdec}
    |F) = \sum_{M \geq 0}\sqrt{\mathcal P_M} \, |F;M)\,,
\end{equation}
the shift gives
\begin{equation}
    |F(v-\theta)) = \sum_{M \geq 0}\sqrt{\mathcal P_M} \, e^{i \theta M} \, |F;M) \,,
\end{equation}
which is proportional to $|F(v))$ only if a single $\mathcal P_M$ is non-zero. In other words, the quantum description of Lunin-Mathur geometries is fundamentally monogamous, because the classical LM geometries exhibit a reparametrisation invariance.

\subsection{Ensemble (in)equivalence across the parameter space}
\label{ssec:ensemble_inequivalence_parameter_space}

In the previous subsection, we have shown that the projected coherent state is the fundamental notion to consider. Nevertheless, the Glauber state, in the canonical ensemble, is in principle easier to work with. In \cite{Alday:2006nd,Balasubramanian:2008da}, the authors assume that the two descriptions agree at large $N_{\rm cl}$. We now ask for which curves in the moduli space of curves the matching is well-justified.

We start with the canonical point of view, with the Glauber state decomposed into microcanonical Hilbert spaces $\mathcal{H}_N$ as in \eqref{eq:glaubdec}. One important feature of ensemble equivalence is that $|F)$ should not have non-trivial overlap with any microcanonical Hilbert space $\mathcal{H}_N$ when $N$ differs macroscopically from the classical charge, $N_{\rm cl} = \langle \hat{N} \rangle$. Here, macroscopic means that we rescale all observables $\hat{N}$ by $\langle \hat{N} \rangle$. In other words, given any $\varepsilon>0$, we are interested in the probability 
\begin{equation}
    \mathbb{P}\left( \left| \frac{\hat{N}}{\langle \hat{N} \rangle} - 1 \right| \geq \varepsilon \right) \,,
\end{equation}
and in particular whether it vanishes as $N_{\rm cl} \rightarrow \infty$.
We now recall Chebyshev's inequality, namely $\mathbb{P}\left( \left| \hat{N} - \langle \hat{N} \rangle \right| \geq \varepsilon \langle \hat{N} \rangle \right) \leq \frac{\mathrm{Var}(\hat{N})}{\varepsilon^2 \langle \hat{N} \rangle^2} $. Therefore, a sufficient condition for ensemble equivalence is
\begin{equation} \label{sufficient_cond_ens_equiv}
    \lim_{N_{\rm cl} \rightarrow \infty} \frac{\mathrm{Var}(\hat{N})}{\langle \hat{N} \rangle^2} = 0 \,,
\end{equation}
which, in terms of the Fourier coefficients of the Lunin-Mathur curve, leads us to compare 
\begin{equation}
    \langle \hat{N} \rangle^2= \left( \sum_{n, I} n  \left|\alpha_n^I\right|^{2} \right)^2 \qquad
\text{with} \qquad
    \mathrm{Var}(\hat{N}) = \sum_{n, I} n^2 \left|\alpha_n^I\right|^{2} 
\end{equation}
in the large $N_{\rm cl}$ limit.

The condition \eqref{sufficient_cond_ens_equiv} is useful for any operator $\hat{\mathcal O}$ that commutes with $\hat N$ in the context of ensemble equivalence. Indeed, the decomposition \eqref{eq:glaubdec} yields
\begin{equation}
    (F|\hat{\mathcal O}|F) = \sum_{M\geq0} \; \mathcal P_M\; (F;M| \,\hat{\mathcal O} \,|F;M)\,,
\end{equation}
so the canonical expectation value, $(F|\hat{\mathcal O}|F)$, is an average of the microcanonical ones, weighted by the probabilities $\mathcal P_M$. Therefore, if $\mathcal P_M$ is sharply peaked around $M=N_{\rm cl}$, and if the microcanonical expectation values $(F;M|\hat{\mathcal O}|F;M)$ vary slowly at the macroscopic scale with $\frac{M}{N_\mathrm{cl}}$, then 
\begin{equation}
    (F|\hat{\mathcal O}|F) \simeq (F;N_\mathrm{cl}|\hat{\mathcal O}|F;N_\mathrm{cl}) \,.
\end{equation}

Finally, although the condition \eqref{sufficient_cond_ens_equiv} is only a sufficient one, we will use it as our criterion to test ensemble equivalence in this work. For example, any set of LM coefficients of the form \eqref{sequence_not_equiv_example} does not satisfy the ensemble-equivalence criterion. The reason, essentially, is that the amplitudes $|\alpha_n^I|$ of these curves decrease too slowly as $n \to \infty$. On the contrary, as we will see in Section \ref{sec:3-Shannon_entropy_coherent_states}, the Glauber coherent states that maximise the canonical Shannon entropy (with respect to the usual Fock space) exhibit an exponential decrease, $|\alpha_n^I|\sim e^{-\frac{\beta}{2}n}$; and they do satisfy this ensemble-equivalence criterion.

\section{The Shannon entropy of coherent states}
\label{sec:3-Shannon_entropy_coherent_states}

In a Hilbert space spanned by the vectors $\{|e_i\rangle\}$, the Shannon/Gibbs/von Neumann entropy of a (normalised) state $|\psi\rangle = \sum_i c_i |e_i\rangle$ with respect to that basis is
\begin{equation}
    S_{\rm Shannon}\left[|\psi \rangle \right] = - \sum_i p_i \log p_i \,, \quad \text{where } \quad p_i = |c_i|^2\,.
\end{equation}
For a density matrix $\hat \rho$, the von Neumann entropy with respect to that basis is
\begin{equation}
    S_{\rm vN}\left[\hat \rho \right] = - \sum_i p_i \log p_i \,, \quad \text{where } \quad p_i=\langle e_i| \hat\rho |e_i \rangle\,.
\end{equation}
Note that the Shannon/von Neumann entropy is a basis-dependent quantity. We use the Fock basis \eqref{LM_fockbasis}, whose elements are the microstates of the two-charge system; the Shannon entropy then measures over how many microstates a given geometry is spread. In this section we work in the polygamous scheme, with the unconstrained Fock basis, and call the result the \emph{canonical} Shannon entropy. The monogamous version, for the projected state \eqref{LM_cohstateN}, is discussed in Appendix \ref{appx:proj}.

\subsection{The (canonical) Shannon entropy of a pure coherent state}

In this subsection, we compute the Shannon entropy of the Glauber state, parametrised by $\{\alpha_n^I\}$, with respect to the Fock basis, $|\{\mu_{n,I}\}\rangle$. 
Looking at \eqref{LM_cohstate}, the probability of finding $|\{\alpha_n^I\})\equiv |\{\alpha\})$ in the Fock state $|\{\mu_{n,I}\}\rangle \equiv |\{\mu\}\rangle$ is
\begin{equation} \label{LM_coeffs}
|(\{\alpha\}|\{\mu\}\rangle|^2\equiv 
p_{\{\alpha\}}(\{ \mu \}) = e^{-\sum|\alpha^I_n|^2}\prod_{n,I} \frac{(|\alpha^I_n|^2)^{\mu_{n,I}}}{\mu_{n,I}!} \,, 
\end{equation}
which we recognise as a product of independent Poisson distributions
\begin{equation} \label{product_Poiss_distrib}
    p_{\{\alpha\}}(\{\mu\}) = \prod_{n,I} p^{\rm Pois}_{|\alpha^I_n|^2}(\mu_{n,I})\,. 
\end{equation}

Note that within the polygamous scheme, the $p_{\{\alpha\}}(\{ \mu \}) $ is a well-defined probability distribution, since
\begin{subequations}
\begin{align}
    \sum_{\{\mu\}} p_{\{\alpha\}}(\{\mu\}) 
    &= \sum_{\{\mu\}} \prod_{n,I} p^{\rm Pois}_{|\alpha^I_n|^2}(\{\mu_{n,I}\}) \\
    &= \prod_{n,I} \sum_{\mu_{n,I}=0}^\infty  p^{\rm Pois}_{|\alpha^I_n|^2}(\{\mu_{n,I}\})
    = \prod_{n,I} 1 = 1 \,.
\end{align}
\end{subequations}
The first equality of the second line holds only in the polygamous scheme. If we constrain $\sum_{n,I}n \mu_{n,I}=N$ for the allowed Fock states $|\{\mu\}\rangle$ in the sum, then the equality no longer holds.

The Shannon entropy then follows:
\begin{subequations}
\begin{align}
    S\big[ \,|\{\alpha\})\,\big]
    &=-\sum_{\{\mu\}} p_{\{\alpha\}}(\{\mu\}) \,  \log p_{\{\alpha\}}(\{\mu\}) \\
    &= - \sum_{n,I}\sum_{\{\mu\}} \left( \prod_{m,J} p^{\rm Pois}_{|\alpha^J_m|^2}(\mu_{m,J}) \right)  \log p^{\rm Pois}_{|\alpha_n^I|^2}(\mu_{n,I}) \,.
\end{align}
\end{subequations}
In the above expression, at fixed $(n,I)$, the sum over $\{\mu\}$ consists of summing over all the $\mu_{m,J}$ from 0 to $\infty$. We exchange the sum and the product, and for each $(m,J)\neq (n,I)$, we use that $\sum_{\mu_{m,J}=0}^\infty p^{\rm Pois}_{|\alpha^J_m|^2}(\mu_{m,J}) =1$, so that
\begin{equation}
    S\big[ \,|\{\alpha\})\,\big] = -\sum_{n,I} p^{\rm Pois}_{|\alpha_n^I|^2}(\mu_{n,I}) \, \log p^{\rm Pois}_{|\alpha_n^I|^2}(\mu_{n,I}) \,.
\end{equation}
In other words, the Shannon entropy of \eqref{product_Poiss_distrib} is the sum of the Shannon entropies of the individual Poisson distributions
\begin{equation} \label{LM_entr}
    S\big[ \,|\{\alpha\})\,\big] = \sum_{n,I} s_{\rm Poisson}(|\alpha_n^I|^2) \,,  
\end{equation}
where
\begin{equation} \label{LM_sPois}
    s_{\rm Poisson}(\lambda) \equiv - \sum_{k \geq 0}p^{\rm Pois}_{\lambda}(k) \, \log p^{\rm Pois}_\lambda (k) \,.
\end{equation}

\paragraph{The coherent state with the largest entropy.}
We now maximise the (polygamous) Shannon entropy \eqref{LM_entr}, subject to the curve constraint \eqref{LM_constr}. We thus introduce a Lagrange multiplier, $\beta$, and consider the quantity
\begin{equation}
    -\mathcal L = \sum_{n,I} s_{\rm Poisson}(|\alpha_n^I|^2) - \beta \left( \sum_{n,I} n \, |\alpha_n^I|^2 - N \right) \,,
\end{equation}
whose extremisation $\frac{\partial \mathcal L}{\partial \alpha_n^I} = 0$ gives, mode by mode,
\begin{equation} 
    s_{\rm Poisson}'(|\alpha_n^I|^2) = \beta n \,.
\end{equation}
One can show (see Appendix \ref{appx:calculation-temperature}) that $s_{\rm Poisson}'$ is an invertible function, and so one can deduce the large-$n$ behaviour of $|\alpha_n^I|^2$
\begin{equation} \label{exp_decrease_coherent_maxS}
    |\alpha_n^I| \sim e^{-\frac{\beta n}{2}} \,.
\end{equation}

In the canonical ensemble (\textit{i.e.} in the polygamous situation), in the large $N_{\rm cl}$ limit, one can express $\langle \hat{N} \rangle$ and $\mathrm{Var}(\hat{N})$ in terms of the inverse temperature, $\beta$:
\begin{equation}
    \langle \hat{N} \rangle \simeq \frac{4\zeta_{\rm Pois}}{\beta^2} \,, \qquad
    \mathrm{Var}(\hat{N}) \simeq \frac{4 \eta_{\rm Pois}}{\beta^3} \,,
\end{equation}
where $\zeta_{\rm Pois}$ and $\eta_{\rm Pois}$ are numerical factors whose expressions involve $s_{\rm Poisson}$ and are given in Appendix \ref{appx:calculation-temperature}. Here we have taken the number of flavours, labelled by $I$, to be $d=4$. Eliminating $\beta$ in the above equations gives
\begin{equation}
    \frac{\Delta \hat N}{\langle \hat N \rangle} \simeq \sqrt{\frac{\eta_{\rm Pois}}{2\zeta_{\rm Pois}^{3/2}}} \frac{1}{\langle \hat N \rangle^{1/4}} \,,
\end{equation}
which ensures that the sufficient condition for ensemble equivalence \eqref{sufficient_cond_ens_equiv} is satisfied.
As anticipated in Section \ref{ssec:ensemble_inequivalence_parameter_space}, the set of $\alpha_n^I$ that maximises the polygamous Shannon entropy gives rise to exponentially suppressed high-frequency modes, which in turn ensures ensemble equivalence.

Coming back to the maximum of the Shannon entropy \eqref{LM_entr}, the same thermodynamic technique as in the paragraph above expresses it in terms of inverse temperature, $S_{\rm max} \simeq \frac{8 \zeta_{\rm Pois}}{\beta}$, which gives
\begin{equation} \label{LM_Smax}
    S_{\rm max}\big[ \,|\{\alpha\})\,\big] = 4 \sqrt{\zeta_{\rm Pois} N_{\rm cl}}
    = 4 \sqrt{\zeta_{\rm Pois} N_1 N_5} \,.
\end{equation}
Numerically, we find $\zeta_{\rm Pois} \approx 1.37357$. The value is smaller than the Bose-Einstein value $\zeta_{\rm Pois}<\zeta_\mathrm{BE}=\frac{\pi^2}{6}$, which is what is needed to recover the entropy of the small black hole, as we will see in the next subsection.
To summarise, the Shannon entropy of a Lunin-Mathur Glauber coherent state in the (canonical) Fock basis is a sum of Poisson entropies over the modes. It has the same $\sqrt{N_1N_5}$ scaling as the D1-D5 black-hole entropy, but with a smaller coefficient set by $\zeta_{\rm Pois}$.

\subsection{Ensembles of coherent states and the two-charge entropy
}
\label{sec:ensembles_coh_state}

The entropy \eqref{LM_Smax} of a coherent state has the $\sqrt{N_1N_5}$ growth of the two-charge system, but its coefficient is fixed by $\zeta_{\rm Pois}$. In this subsection we explain where the remainder comes from. We first show that the value of this coefficient is a consequence of the Poisson statistics that a coherent state imposes on every mode. We then show that the entropy of the small black hole in string theory is recovered by a statistical mixture of coherent states, that is, by an ensemble of Lunin-Mathur geometries; and we identify this ensemble.

\paragraph{Beyond Poisson statistics.}
The derivation of \eqref{LM_Smax} never used the explicit form of $s_{\rm Poisson}$ (see Appendix \ref{appx:calculation-temperature} for details). It only used that the modes are independent, so that the entropy is a sum of single-mode entropies $s(\lambda_{n,I})$ depending on the mean occupation $\lambda_{n,I}=|\alpha_n^I|^2$, and that $s'$ is decreasing and invertible. For any such $s$, extremising $\sum_{n,I} s(\lambda_{n,I})$ at fixed $\sum_{n,I} n \, \lambda_{n,I} = N$ gives $s'(\lambda_{n,I}) = \beta n$, and in the continuum limit
\begin{equation} \label{zetas}
    S \simeq 2 \sqrt{d \, \zeta_s \, N}\,, \quad \text{with} \quad \zeta_s \equiv \frac12 \int_0^\infty s'(\lambda)^2 \, d\lambda\,.
\end{equation}
The coefficient of $\sqrt{N}$ is therefore decided entirely by the statistics of a single mode.

Let us replace the Poisson distribution of each occupation number by the geometric distribution of the same mean $\lambda$,
\begin{equation} \label{geomdist}
    p_{\lambda}(k) = \frac{1}{1+\lambda}\left( \frac{\lambda}{1+\lambda} \right)^k\,,\quad k=0,1,2,\cdots \,,
\end{equation}
which is the Bose-Einstein distribution of the occupation number of a single bosonic mode in thermal equilibrium.\footnote{The term ``Bose-Einstein distribution'' usually refers to the mean occupation number $\langle k \rangle = (e^{\beta \varepsilon}-1)^{-1}$. Here we use it for the probability distribution of the occupation number $k$ of one bosonic mode in thermal equilibrium $p(k) = e^{- \beta \varepsilon k}/Z\,,$ $Z = \sum_{k\geq0} e^{-\beta \varepsilon k} = (1-e^{-\beta \varepsilon})^{-1}$, so $p(k) = (1-q)q^k$\,, $q=e^{-\beta \varepsilon}$. This is a geometric distribution in $k$ whose mean is $\lambda = \sum_k k p(k) = \frac{q}{1-q}$, which is the Bose-Einstein formula for $q = \lambda/(1+\lambda)$.}

Its entropy is
\begin{equation}
    s_\mathrm{BE}(\lambda) = (1+\lambda)\log (1+\lambda )- \lambda \log \lambda\,,
\end{equation}
and the condition $s'_\mathrm{BE}(\lambda_n) = \beta n$ can be inverted in closed form,
\begin{equation} \label{eq:BEmean}
    \lambda_n = \frac{1}{e^{\beta n}-1}\,.
\end{equation}
The Lagrange multiplier $\beta$ is now literally an inverse temperature, and the  profile is the Bose-Einstein occupation of a gas of $d$ species of bosons with energies $n$. Changing variables to $x = s'_\mathrm{BE}(\lambda)$ in \eqref{zetas} and integrating by parts once,
\begin{equation}
    \zeta_\mathrm{BE} =  \frac12 \int_0^\infty s_{\mathrm{BE}}'(\lambda)^2 \, d\lambda = \frac12 \int_0^\infty \frac{x^2 e^x}{(e^x-1)^2} \,dx = \int_0^\infty \frac{x\,dx}{e^x-1} = \zeta(2) = \frac{\pi^2}{6}\,,
\end{equation}
so that
\begin{equation} \label{LM_SBE}
    S_\mathrm{BE} = 2 \pi \sqrt{\frac{dN}{6}}\,.
\end{equation}
This is the Hardy-Ramanujan growth of the number of partitions of $N$ into parts of $d$ flavours. In other words, \eqref{LM_SBE} is the microscopic entropy of the two-charge system for the $d$ bosonic flavours that we keep.\footnote{The full D1-D5 system has 8 bosonic and 8 fermionic flavours, $c=12$, and entropy $2\pi \sqrt{2N_1 N_5}$. Restricting to the $d=4$ bosonic oscillators in the $\mathbb R^4$ directions gives $c=4$.} Comparing with \eqref{LM_Smax}, the best coherent state reaches the fraction $\sqrt{\zeta_{\rm Pois}/\zeta(2)} \approx 0.91$ of this entropy.

\begin{figure}[!ht]
    \centering
    \includegraphics[width=1\linewidth]{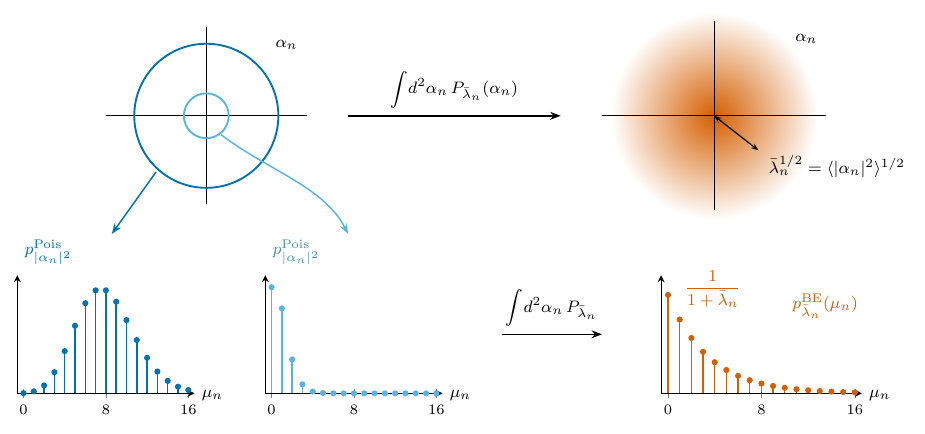}
    \caption{Schematic origin of a single-mode thermal density matrix $\hat{\rho}_n$, made of individual coherent states $|\alpha_n)$. Coherent states of different radii in the $\alpha_n$ plane have Poisson statistics with different means (left). Averaging over $\alpha_n$ with the Gaussian weight \eqref{eq_gaussian_weight} of variance $\bar \lambda_n$ produces the geometric, or Bose-Einstein, distribution (right).}
    \label{fig:one_mode_thermal}
\end{figure}

\paragraph{The single-mode thermal density matrix.}
It is natural to ask which states have the two-charge entropy \eqref{LM_SBE}. Not a coherent state: each of its modes is Poisson-distributed, and the optimisation over $\{ \alpha_n^I\}$ performed above already gives the best a coherent state can do. We therefore turn to mixtures of coherent states, and start with a single mode. Since the coherent states are overcomplete, a density matrix can be written in the Glauber-Sudarshan $P$-representation,

\begin{equation} 
    \hat\rho = \int d^2 \alpha\, P(\alpha) \, |\alpha )(\alpha|\,,
\end{equation}
where $P(\alpha)$ is a probability density on the complex plane spanned by $\alpha$: $\int d^2 \alpha\, P(\alpha)=1$.
(For example, a single-mode coherent state $|\alpha_0)$, i.e. a single mode of the LM geometry, corresponds to $P(\alpha) = \delta^2(\alpha - \alpha_0)$.) The Shannon/von Neumann entropy in the Fock basis depends only on the diagonal elements of $\hat \rho$,
\begin{equation} 
    p(k) \equiv \langle k| \hat\rho |k\rangle = \int d^2 \alpha \, P(\alpha)\, e^{-|\alpha|^2} \frac{|\alpha|^{2k}}{k!}\,.
\end{equation}
These diagonal matrix elements give the probability distribution of the occupation number $k$. The distribution $p(k)$ result from integrating over various Poisson distributions, $p^{\rm Pois}_{|\alpha|^2}(k)$, with a weight $P(\alpha)$, see left side of Fig. \ref{fig:one_mode_thermal}.

For a phase-independent probability density $P(\alpha)=P(|\alpha|)$, one can integrate over the phase of $\alpha$ and express the remaining integral in terms of $\lambda = |\alpha|^2$:
\begin{subequations}
\begin{align}
    p(k) &= 2 \pi \int_0^\infty d|\alpha| \, |\alpha| P(|\alpha|) \, e^{-|\alpha|^2} \frac{|\alpha|^{2k}}{k!} \\
    &= \pi \int_0^\infty d\lambda \, P(\sqrt{\lambda})\, e^{-\lambda}\frac{\lambda^k}{k!}\,.
\end{align}
\end{subequations}

The question of which probability density $P$ reproduces the entropy \eqref{LM_SBE} thus amounts to identifying the statistical mixture of coherent states whose individual Poisson distributions collectively reproduce the Bose-Einstein distribution \eqref{geomdist}. This is achieved by distributing $\alpha$ according to a complex Gaussian,
\begin{equation} \label{eq_gaussian_weight}
    P_{\bar\lambda}(\alpha) = \frac{e^{-|\alpha|^2/\bar\lambda}}{\pi \bar\lambda} \,,
\end{equation}
where $\bar{\lambda} = \langle |\alpha|^2 \rangle_P$ is the mean occupation number of the mixture. Indeed, integrating over the Poisson distributions with this weight gives
\begin{subequations}
\begin{align}
    p(k) 
    &=  \int_0^\infty d\lambda \, \frac{\lambda^k}{k!} \, \frac{e^{-\lambda(1+1/\bar\lambda)}}{\bar\lambda} \\
    &= \frac{1}{1+\bar\lambda} \left( \frac{\bar \lambda}{1+\bar \lambda} \right)^k\,.
\end{align}
\end{subequations}
Besides, the Gaussian weight \eqref{eq_gaussian_weight} is the unique phase-independent probability density that reproduces these occupation probabilities.%
\footnote{
Indeed, the probability generating function of $p(k)$,
\begin{equation}
    \sum_k p(k)z^k =\pi \int_0^\infty d\lambda \, P(\sqrt{\lambda}) e^{-\lambda(1-z)} \,,
\end{equation}
is the Laplace transform of $\pi P(\sqrt{\lambda})$, and vice versa. Therefore, the distribution of the occupation numbers uniquely determines the radial distribution of the coherent states.
}
Finally, the corresponding density matrix is the thermal state with mean $\bar \lambda$,
\begin{equation}
    \hat\rho_\mathrm{th} = (1-q) \sum_{k\geq 0} q^k \, |k \rangle \langle k|\,,
\end{equation}
where $q = \frac{\bar \lambda }{1+\bar \lambda}$. The resulting single-mode thermal density matrix is illustrated in Fig. \ref{fig:one_mode_thermal}.

\begin{figure}[!ht]
    \centering
    \includegraphics[width=1\linewidth]{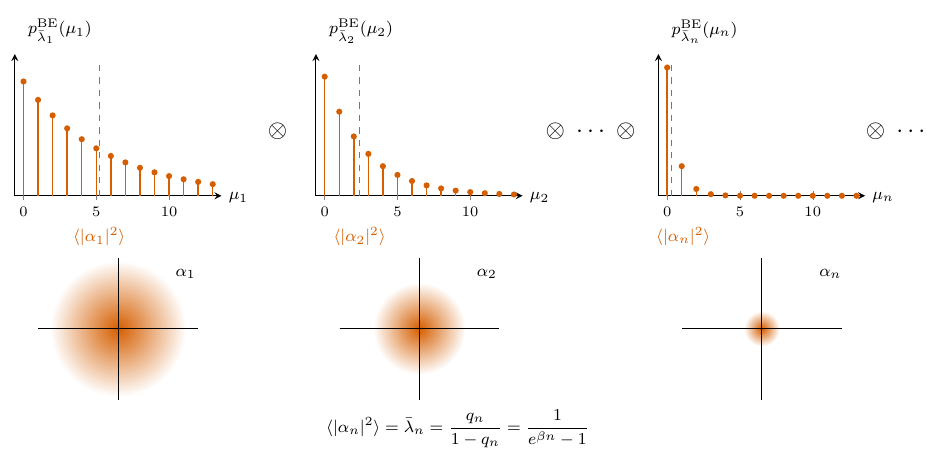}
    \caption{The thermal state in the Fock basis is tensor a product of individual Bose-Einstein distributions (top part of the Figure). 
    Compared to Fig. \ref{fig:poisson_alphadecay}), the circle of fixed radius of the pure coherent state is replaced by a Gaussian distribution in each $\alpha_n$ plane, whose width decreases with the mode number following \eqref{decrease_mean_gaussian} (bottom of Figure). Since the decrease is exponential and comparable to \eqref{exp_decrease_coherent_maxS}, ensemble equivalence is typically satisfied.}
    \label{fig:all_modes}
\end{figure}

\paragraph{Total density matrix.}
We apply \eqref{eq_gaussian_weight} to every oscillator, with the mean occupation \eqref{eq:BEmean}. The coefficients $\alpha_n^I$ are then independent complex Gaussian variables with
\begin{equation} \label{decrease_mean_gaussian}
    \langle \alpha_n^I \rangle = 0 \quad \text{and} \quad \langle |\alpha_n^I|^2\rangle =\frac{1}{e^{\beta n}-1}\,.
\end{equation}
Since the $\alpha_n^I$ are the Fourier coefficients of the profile, this is an ensemble of random curves $F^I(v)$ with independent Gaussian Fourier modes, whose width decreases with the mode number, see Figure \ref{fig:all_modes}. 

The density matrix of the ensemble is
\begin{subequations} \label{eq:rhotot}
\begin{align}
    \hat\rho_\mathrm{tot} & = \bigotimes_{n,I} \hat\rho_{n,I}= \bigotimes_{n,I} \left[ (1-q_{n,I}) \sum_{\mu_{n,I} \geq 0} (q_{n,I})^{\mu_{n,I}} \, |\mu_{n,I} \rangle \langle \mu_{n,I}| \right] \\
    &= \prod_{n}(1 - e^{-\beta n})^d\sum_{\{ \mu \}}e^{-\beta \sum n \mu_{n,I}} | \{ \mu\} \rangle \langle \{ \mu \} | = \frac{e^{-\beta \hat N}}{Z(\beta)}\,, 
\end{align}
\end{subequations}
with $Z(\beta) = \prod_{n \geq 1} (1-e^{-\beta n})^{-d}$. This is the Gibbs state of the oscillators with Hamiltonian $\hat N$, which is the state that \cite{Alday:2006nd,Balasubramanian:2008da} take to be dual to the $M=0$ BTZ black hole.

Because $\hat\rho_\mathrm{tot}$ is diagonal in the Fock basis, its Shannon entropy coincides with its von Neumann entropy, and since $\langle \hat N \rangle = N_{cl}$, it is the two-charge entropy \eqref{LM_SBE}. The missing fraction of a single coherent state is thus the entropy of mixing over geometries: no single Lunin-Mathur coherent state carries the entropy of the two-charge system in the Fock basis, but the Gaussian ensemble of them does.

Like the Glauber state, the density matrix \eqref{eq:rhotot} is canonical: it fixes $\hat N$ only on average, with $\mathrm{Var}(\hat N) = \partial_\beta^2 \log Z \simeq 2 d \, \zeta(2)/\beta^3 \propto N^{3/2}$, so that $\Delta N/N \sim N^{-1/4}$. Whether it can be regarded as the thermal state of the D1-D5 system at fixed $N=N_1N_5$, and how the Gaussian measure on the Fourier coefficients compares with the measure on the phase space of curves, are the subject of the next section.

\section{Entropy-typicality vs phase-space typicality}
\label{sec:4-entropy_typicality_vs_phase-space}

The ensemble of Section \ref{sec:ensembles_coh_state} is a probability measure on the space of Lunin-Mathur curves, i.e. on the moduli space. This is a Gaussian `blob' centred at $\{\alpha_n^I \} = 0$, whose width in each Fourier mode is fixed by the Bose-Einstein occupation \eqref{eq:BEmean}. The same space carries a second natural measure, the Liouville measure of the symplectic form that Rychkov derived from supergravity in \cite{Rychkov:2005ji}. In this section we compare the two. We call a curve \emph{entropy-typical} if it is typical for the Gaussian ensemble, which reproduces the two-charge entropy \eqref{LM_SBE}, and \emph{phase-space typical} if it is typical for the uniform Liouville measure at fixed $N$. We will find that the two notions coincide when only modes with frequencies $n \ll \sqrt{N}$ are kept, and that they differ exponentially once higher modes are included.

The reason to single out the Liouville measure is the following. A symplectic form $\Omega$ on a phase space of dimension $2M$ provides two things at once. It defines the Poisson bracket, and hence, upon quantisation, the commutators; also, it defines a volume element, $\Omega^M/M!$, which is invariant under canonical transformations and is therefore the only notion of a uniform distribution that does not depend on a choice of coordinates. The two are tied together by the semiclassical rule that a region of Liouville volume $V$, measured in units of $(2 \pi \hbar)^M$, supports approximately $V$ quantum states. It is this rule that makes the phase-space volume a candidate for counting microstates, and typicality with respect to the Liouville measure serves as a classical proxy for typicality among microstates. The purpose of this section is to test how good this proxy is for Lunin-Mathur curves.

\paragraph{The symplectic measure.}

The symplectic form on the space of Lunin-Mathur curves was obtained in \cite{Rychkov:2005ji} by restricting the supergravity action to this family of solutions. In terms of the dimensionful profile $F^I_{\rm phys}(s)$,%
\footnote{The physical profile $F^I_{\rm phys}(s)$ appearing in \eqref{lunin-mathur_supergravity} and the dimensionless profile $F^I(\sigma)$ in \eqref{fourier_decomp} are related by $F^I_{\rm phys}(s) = \frac{\mu}{\sqrt 2}\,F^I(\sigma)$, with $\sigma = 2\pi s/L$}
the symplectic form of \cite{Rychkov:2005ji} is
\begin{equation}
    \Omega = \frac{1}{2 \pi \mu^2} \sum_I \int_0^L ds \; \delta {F^{I}_{\rm phys}}'(s) \, \wedge \, \delta F^I_{\rm phys}(s) \,,
\end{equation}
where $\mu=\frac{g_s}{R_y\sqrt{V_4}}$ depends on the geometric data of the compactification space $\mathbf{S}^1_y \times \mathbf{T}^4$.
Inserting the Fourier expansion, the factor of $n$ produced by the derivative is cancelled by the normalisation $1/\sqrt{n}$ of the two coefficients, and
\begin{equation} \label{eq:formOmg}
    \Omega = i \sum_{n,I} \delta \bar \alpha_n^I \, \wedge \, \delta \alpha_n^I \,.
\end{equation}
The form \eqref{eq:formOmg} is thus the classical counterpart of the independent oscillators of Section \ref{sec:2-coherent_states_and_ensembles}, and the label $\{\alpha \}$ of a Glauber coherent state is a point in the phase space on which $\Omega$ is defined.

The classical oscillation number $N_{\rm cl} = \sum n |\alpha_n^I|^2$ generates, through these brackets, the shifts $\eqref{LM_coeffsets}$ of the parameter along the curve.
In other words, one can view $\mathcal{M}$ as the classical phase space in the canonical ensemble, where $N_{\rm cl}$ is unconstrained. This unconstrained phase space is foliated by an union of microcanonical phase spaces, $\mathcal{M}_{N_{\rm cl}}$, on which the energies are constrained to be $\sum n |\alpha_n^I|^2 = N_{\rm cl}$.

\paragraph{From the symplectic form to the Liouville measure.}
As seen from the expression of the symplectic form \eqref{eq:formOmg}, the dimension of the phase space $\mathcal{M}$ depends on the number of modes $(n, I)$ one considers.
To make the dimension of the phase space finite, we introduce a cutoff, $\Lambda$, and keep the modes $1 \leq n\leq \Lambda$ below the cutoff. As such, the phase space $\mathcal{M}$ has real dimension $2M$ with $M = d \Lambda$ (where $d$ is the number of flavours for the index $I$); the role of the cutoff $\Lambda$ is discussed below. In polar coordinates, $\alpha_n^I = \sqrt{\lambda_{n,I}}\,e^{i \theta_{n,I}}$, the form \eqref{eq:formOmg} becomes
\begin{equation}
    \Omega = \sum_{n,I} \, d\theta_{n,I} \, \wedge \, d\lambda_{n,I}\,,
\end{equation}
so that the occupations $\lambda_{n,I}= |\alpha_{n}^I|^2$ are the action variables conjugate to the phases. Taking the top power of $\Omega$ and dividing by $(2\pi)^M$, that is, measuring volumes in units of a quantum cell with $\hbar=1$, we obtain the Liouville measure
\begin{equation} \label{eq:flat_meas}
    d\Gamma= \frac{1}{(2\pi)^M} \left |\frac{\Omega^M}{M!} \right|= \prod_{n,I} \frac{d^2 \alpha_n^I}{\pi} = \prod_{n,I} d\lambda_{n,I} \, \frac{d\theta_{n,I}}{2\pi}\,.
\end{equation}
It is flat in the Fourier coefficients, and uniform in the occupations $\lambda_{n,I}$ and in the phases.

\paragraph{The uniform ensemble.}
The flat measure \eqref{eq:flat_meas} cannot be normalised on $\mathcal{M}=\mathbb C^M$, but the constraint \eqref{LM_constr} selects a compact surface, on which the uniform (microcanonical) measure is
\begin{equation} \label{eq:unifmeas}
    d \mathbb P_{\rm unif} = \frac{1}{\mathcal Z_{N,\Lambda}} \; \delta \left( N - \sum_{n,I} n \, |\alpha_n^I|^2 \right) \, d\Gamma\,.
\end{equation}
The physical moduli space is the quotient of this surface by the shifts \eqref{LM_coeffsets}; since both measures we compare are invariant under them, the quotient plays no role below. In the rescaled coordinates $z_n^I = \sqrt{n}\, \alpha_n^I$, the constraint surface is a sphere of radius $\sqrt{N}$ in $\mathbb C^M$ and $d\Gamma = (\Lambda!)^{-d} \prod d^2 z_n^I/\pi$, so that the ball $\mathcal B_{N,\Lambda} = \{ \sum n \, |\alpha_n^I|^2 \leq N \}$ and its boundary have
\begin{equation} \label{eq:vol_beta}
    \mathrm{Vol}_\Gamma(\mathcal B_{N,\Lambda}) = \frac{N^M}{M!(\Lambda!)^d}\,, \quad \mathcal M_{N,\Lambda} = \partial_N \mathrm{Vol}_\Gamma(\mathcal B_{N,\Lambda}) = \frac{N^{M-1}}{(M-1)!(\Lambda!)^d}\,.
\end{equation}
The measure \eqref{eq:unifmeas} is symmetric under permutations of the $z_n^I$, hence
\begin{equation} \label{eq:prof_unif}
    \langle \, |\alpha_n^I|^2 \, \rangle_{\rm unif} = \frac{N}{d \Lambda\, n}\,, \quad \langle \, n \, |\alpha_n^I|^2 \,\rangle_{\rm unif} = \frac{N}{d\Lambda}\,.
\end{equation}
This is classical equipartition: every oscillator carries the same share of the oscillation number. Note that, although the Liouville measure \eqref{eq:flat_meas} is flat in the $\alpha_n^I$, the constraint surface \eqref{LM_constr} is an ellipsoid in these coordinates, with semi-axes $\sqrt{N/n}$; it is a sphere only in the $z_n^I$. The mean amplitudes are therefore unequal, $\langle |\alpha_n^I|^2 \rangle_{\rm unif} \propto 1/n$ (first equation of \eqref{eq:prof_unif}), in precisely the way that makes every mode carry the same share of the oscillation energy (second equation in \eqref{eq:prof_unif}). At large $M$ the same profile is obtained from the classical canonical measure $e^{-\beta_{\rm cl}N_{\rm cl}}d \Gamma$ with $\beta_{\rm cl} = d\Lambda/N$.

\paragraph{The Gaussian ensemble.}
Applying the weight \eqref{eq_gaussian_weight} to every mode, the ensemble of section \ref{sec:ensembles_coh_state} has the density
\begin{equation} \label{eq:Pth}
    d\mathbb P_{\rm th} = \prod_{n,I} (e^{\beta n}-1)\; \mathrm{exp}\left[ - \sum_{n,I}(e^{\beta n} - 1) |\alpha_n^I|^2 \right] d \Gamma
\end{equation}
with respect to the Liouville measure. It is an anisotropic Gaussian whose principal axes are the Fourier modes, with
\begin{equation} \label{eq:prof_th}
    \langle |\alpha_n^I|^2 \rangle_{\rm th} = \frac{1}{e^{\beta n}-1} \simeq \begin{cases}
        \frac{1}{\beta n}\,, & n\ll \beta^{-1}\,, \\[2mm]
        e^{-\beta n}\, &n\gg \beta^{-1}\,,
    \end{cases}
    \quad \beta^{-1} = \frac{\sqrt{6N}}{\pi \sqrt{d}}\,.
\end{equation}
The blob is exponentially squeezed in the directions with $n \gg \sqrt{N}$. We assume $\Lambda \gg \sqrt{N}$ unless stated otherwise, so that the cutoff does not affect the relation between $\beta$ and $N$.

\paragraph{Comparison.}
The two profiles \eqref{eq:prof_unif} and \eqref{eq:prof_th} are related in the same way as the Rayleigh-Jeans and Planck distributions. The correspondence is that the mode number $n$ plays the role of the energy, and $1/\beta$ that of the temperature. In the Gaussian ensemble, the energy of each mode is on average
\begin{equation}
    \langle n\, |\alpha_n^I|^2 \rangle_{\rm th} = \frac{n}{e^{\beta n}-1} \simeq \begin{cases}
        \frac{1}{\beta}\,, & n\ll \beta^{-1}\,, \\[2mm]
        n\,e^{-\beta n}\, &n\gg \beta^{-1}\,,
    \end{cases}
\end{equation}
that is, equipartition at temperature $1/\beta$ for the low-frequency modes, while the high-frequency modes are frozen out. In the uniform ensemble, all oscillators carry the same share \eqref{eq:prof_unif}, which is equipartition at the classical temperature $T_{\rm cl} = N/(d\Lambda)$. Both occupations fall off as $1/n$ for the low modes, with coefficients $1/\beta$ and $T_{\rm cl}$ respectively.

If only modes below the thermal scale are kept, $\Lambda \ll \sqrt{N}$, the inverse temperature of the Gaussian ensemble becomes $\beta = d\Lambda/N$ and the two profiles agree mode by mode. Indeed, repeating the construction of Section \ref{sec:ensembles_coh_state} with the modes $n\leq \Lambda$ only, $\beta$ is fixed by
\begin{equation} \label{eq:Nreg2}
    N_{\rm cl} = d\, \sum_{n=1}^\Lambda \frac{n}{e^{\beta n}-1} \simeq \frac{d\Lambda}{\beta} \quad (\beta \Lambda \ll 1)\,,
\end{equation}
which is self-consistent for $\beta \Lambda = d\Lambda^2/N \ll 1$, and then $\langle |\alpha_n^I|^2\rangle_{\rm th} \simeq 1/(\beta n) = N/(d\Lambda\, n)$. In this regime every mode is highly occupied, $N/(d \Lambda \,n)\geq N/(d\Lambda^2) \gg 1$, and quantum and classical statistics agree, as they must.

For $\Lambda \gg \sqrt{N}$ they differ qualitatively: the Gaussian ensemble keeps its oscillation number in the modes $n \lesssim \sqrt{N}$, whatever the cutoff; whereas the uniform ensemble spreads it evenly up to $n=\Lambda$. The two temperatures are then very different: $1/\beta \sim \sqrt{N}$ does \emph{not} depend on $\Lambda$, while $T_{\rm cl} = N/(d\Lambda)\ll 1/\beta$ decreases as more modes are included, because every new oscillator takes an equal share. 

The symplectic form does not prescribe a value of $\Lambda$, and without a cutoff the uniform measure does not exist: as $\Lambda \to \infty$ the share $N/(d\Lambda)$ of every oscillator tends to zero, which is the ultraviolet catastrophe of classical statistics. The notion of a phase-space typical curve is therefore defined only once $\Lambda$ is chosen. A natural choice is $\Lambda=N$, since in the Hilbert space of fixed $\hat N=N$ no mode with $n >N$ can be excited; this is, however, an input from the quantum theory imposed on a classical measure. We therefore keep $\Lambda$ general and quote this case as an example. In the remainder of the section we quantify the difference in three ways.

\subsection{Upper-half modes comparison}
\label{sec:4_1_upper_halfs}

A simple observable that separates the two ensembles is the fraction of the oscillation number carried by the upper half of the modes kept below the cutoff $\Lambda/2 < n \leq \Lambda$: 
\begin{equation}
    f_{\rm UV} (\{ \alpha \}) = \frac{\sum_{\Lambda/2<n\leq\Lambda,I}\; n \, |\alpha_n^I|^2}{\sum_{ 0\leq n \leq \Lambda,I} \; n \, |\alpha_n^I|^2}\,.
\end{equation}
It takes values in $[0,1]$, it is invariant under the shifts \eqref{LM_coeffsets}, and it is invariant under an overall rescaling of the profile, so that it can be compared between ensembles at fixed and at fluctuating $N_{\rm cl}$.

To see how $f_{\rm UV}$ is distributed in the uniform ensemble, it helps to think of the oscillation number $N_{\rm cl}$ as a fixed amount of energy shared among $M=d\Lambda$ classical oscillators, with $u_n^I = n\, |\alpha_n^I|^2/N_{\rm cl}$ the fraction carried by the oscillator $(n,I)$, which we call its \emph{energy fraction}. The Liouville measure \eqref{eq:flat_meas} is flat in the occupations, and therefore in the energy fractions, so that every way of dividing $N$ among the oscillators is equally likely: the energy fractions are uniformly distributed on the simplex $\sum u_n^I =1$, $u_n^I \geq 0$ (a Dirichlet distribution with all parameters equal to one). No oscillator is preferred, whatever its mode number.

Now, split the oscillators into two subsystems in contact: the $k=M/2$ oscillators with $n>\Lambda/2$, which hold a fraction $x = f_{\rm UV}$ of the total, and the remaining $M-k$ which hold $1-x$ (we take $\Lambda$ even). This is the textbook problem of two bodies exchanging energy. The number of ways in which $k$ classical oscillators can share an energy $x$ grows as $x^{k-1}$, which is their density of states, and the probability of a given division is the product of the densities of states of the two subsystems,
\begin{equation}
    p(x) = \frac{x^{a-1} (1-x)^{b-1}}{B(a,b)}\,, \quad 0\leq x\leq 1\,,
\end{equation}
with $a = k$ and $b=M-k$. This is the $\rm{Beta}$ distribution. Its content is the zeroth law of thermodynamics: $p(x)$ is largest where the two subsystems have the same temperature, that is, the same energy per oscillator, so that the most likely division is in proportion to their sizes, $x = a/(a+b)$; and the fluctuations around it are the usual thermodynamic ones, suppressed by the square root of the number of degrees of freedom. The upper and the lower half of the modes are subsystems of equal size, $a=b=M/2$, hence
\begin{equation}
    f_{\rm UV} \sim \mathrm{Beta} \left( \frac{M}{2},\frac{M}{2} \right)\,, \quad \langle f_{\rm UV} \rangle_{\rm unif} = \frac12\,, \quad \mathrm{Var}_{\rm unif}(f_{\rm UV}) = \frac{1}{4(M+1)} \,.
\end{equation}
A phase-space typical curve carries almost exactly half of its oscillation number in the upper half of its modes. Under the Gaussian ensemble, on the other hand,
\begin{equation}
    \langle N_{\rm UV}\rangle_{\rm th}= d\; \sum_{n >\Lambda/2} \frac{n}{e^{\beta n}-1} \simeq \frac{d}{\beta^2} \left( 1 + \frac{\beta\Lambda}{2} \right)\, e^{-\beta \Lambda/2} \quad (\beta \Lambda \gg 1)\,,
\end{equation}
and dividing by $N_{\rm cl} \simeq d \pi^2 / (6 \beta^2)$,
\begin{equation}
    \frac{\langle N_{\rm UV}\rangle_{\rm th}}{N_{\rm cl}} \simeq \frac{6}{\pi^2} \left( 1 + \frac{\beta\Lambda}{2} \right)\, e^{-\beta \Lambda/2}\,.
\end{equation}
The thermal state has $f_{\rm UV}$ exponentially close to zero. In other words, the energy of the thermal state is carried almost entirely by the low-energy modes.

\subsection{Volume of the blob}

\begin{figure}[!ht]
    \centering
    \includegraphics[width=1\linewidth]{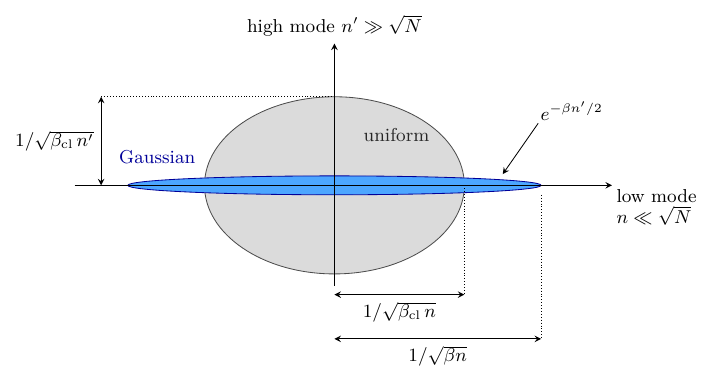}
    \caption{Schematic section of the phase space of curves along one low mode and one high mode, for a cutoff $\Lambda \gg \sqrt{N}$ (not to scale). Grey: the region occupied by phase-space typical curves, whose extent in each mode is the equipartition amplitude of \eqref{eq:prof_unif}, with $\beta_{\rm cl} = d\Lambda/N_{\rm cl}$. Blue: the Gaussian blob, whose extent given by \eqref{eq:prof_th}. Along the low mode both extents fall off as $1/n$, but with different temperatures, $\beta_{\rm cl}/\beta \sim \Lambda/\sqrt{N} \gg 1$, so that the blob reaches beyond the uniform region; along the high mode the blob is exponentially squeezed. The two regions coincide only for $\Lambda \ll \sqrt{N}$, when $\beta =\beta_{\rm cl}$. The ratio \eqref{eq:Rratio} of the two volumes is obtained by comparing, in each of the $M= d \Lambda$ complex $\alpha_n^I$-planes, the area covered by the blob with the area covered by the uniform region, and multiplying the results.}
    \label{fig:blob}
\end{figure}

A more direct measure is the Liouville volume of the region in which the Gaussian ensemble is concentrated. Since a Gaussian has infinite support, we take the ellipsoid
\begin{equation}
    \mathcal E_r = \left \{ \{\alpha\}: \; \sum_{n,I} \frac{|\alpha_n^I|^2}{\bar \lambda_n} \leq r \right\}\,, \quad \bar \lambda_n = \frac{1}{e^{\beta n}-1}\,,
\end{equation}
whose volume follows from rescaling $\alpha_n^I = \sqrt{\bar \lambda_n} \, w_{n,^I}$,
\begin{equation}
    \mathrm{Vol}_\Gamma(\mathcal E_r) = \frac{r^M}{M!} \prod_{n=1}^\Lambda \frac{1}{(e^{\beta n}-1)^d}\,.
\end{equation}
Under \eqref{eq:Pth} each $|\alpha_n^I|^2/\bar \lambda_n$ is exponentially distributed with unit mean, so their sum has mean and variance $M$: almost all of the probability lies in a thin shell around $r=M$, and to leading order we set $r \simeq M = d \Lambda$. Dividing by \eqref{eq:vol_beta}, we consider the ratio
\begin{equation} \label{eq:Rratio}
    \mathcal R(N,\Lambda) \equiv \frac{\mathrm{Vol}_\Gamma(\mathcal E_r)}{\mathrm{Vol}_\Gamma(\mathcal B_{N,\Lambda})} \simeq \prod_{n=1}^\Lambda \left [ \frac{d\Lambda \, n}{N \, (e^{\beta n}-1)}  \right]^d = \prod_{n,I} \frac{\langle |\alpha_n^I|^2 \rangle_{\rm th}}{\langle |\alpha_n^I|^2 \rangle_{\rm unif}} \,.
\end{equation}
The ratio of volumes is the product over modes of the ratios of the mean squared amplitudes. The factors are larger than one for the low modes, in which the Gaussian ensemble has the larger amplitude and the blob extends beyond the ball, and smaller than one above a crossover mode number of order $1/\beta$, up to a logarithm, beyond which they decrease exponentially (see Figure \ref{fig:blob}). The two regions are not contained in one another, so $\mathcal R$ is an upper bound on the fraction of $\mathcal B_{N,\Lambda}$ covered by their intersection.

Taking the logarithm and using $\log (e^{\beta n}-1 ) = \beta n + \log(1- e^{-\beta n})$,
\begin{equation}
    \log \mathcal R \simeq d \Lambda \log\frac{d\Lambda}{N}+d \log \Lambda!- \frac{d\beta}{2}\Lambda(\Lambda+1)- d\sum_{n=1}^\Lambda \log (1- e^{-\beta n})\,.
\end{equation}
For $\Lambda \gg \beta^{-1}$ the last term is $d\pi^2/(6\beta)$, and with Stirling's formula
\begin{equation} \label{eq:logR}
    \log \mathcal R \simeq - \frac{d\beta \Lambda^2}{2}+d\Lambda \left[ \log \frac{d\Lambda^2}{N}-1 \right] + \frac{d \pi^2}{6 \beta} + \cdots \,.
\end{equation}
Each term has a simple origin. The first is the exponential squeezing of the blob in the high modes, $\prod_n e^{-d \beta\, n}$. The second is the volume of the ball: it is what remains of the equipartition amplitudes $N/(d\Lambda\, n)$. The third is $\log Z(\beta) =\frac12 S_{\rm BE}$, the enhancement of the Gaussian amplitudes in the modes below the thermal scale. The first term dominates when $\Lambda/\sqrt{N} \to \infty$, and with $\beta = \pi \sqrt{d/6N}$,
\begin{equation}
    \mathcal R(N,\Lambda) = \mathrm{exp} \left[ - \frac{\pi d^{3/2}}{2 \sqrt{6}} \frac{\Lambda^2}{\sqrt{N}}(1 + o(1)) \right]\,.
\end{equation}
For $\Lambda \sim N^\gamma$ with $\gamma>\frac12$ the suppression is $\mathrm{exp}[-O(N^{2\gamma-1/2})]$. In particular, for $d=4$ and $\Lambda=N$,
\begin{equation}
    \mathcal R(N) = \mathrm{exp} \left[ - \frac{4 \pi}{\sqrt{6}}  N^{3/2} + o (N^{3/2})\right]\,,
\end{equation}
which is parametrically smaller than $e^{-S_{\rm BE}}$. In the opposite regime, $\Lambda \ll \sqrt{N}$, the inverse temperature is given by \eqref{eq:Nreg2}, every factor of \eqref{eq:Rratio} is equal to one at leading order, and $\mathcal R \simeq 1$: the Gaussian blob fills the fixed-$N$ phase space. The three terms of \eqref{eq:logR} become comparable at $\Lambda \sim \sqrt{N}$, which is where the two notions of typicality part ways.

\subsection{Relative importance of ensemble inequivalence in the moduli space}

We can now come back to the question raised in section \ref{sec:2-coherent_states_and_ensembles}: for how many Lunin-Mathur curves do the canonical and the microcanonical descriptions agree? In Section \ref{ssec:ensemble_inequivalence_parameter_space} and Appendix \ref{appx:proj} we saw that the Glauber state of a curve is a good approximation to its projected state when the distribution $\mathcal P_M$ of the oscillation number \eqref{eq:gaussPM} is narrow, and that its width is set by
\begin{equation}
    \sigma^2 \equiv \mathrm{Var}(\hat N) = \sum_{n,I} n^2 \, |\alpha_n^I|^2 \,.
\end{equation}
To answer this question, we need a measure on the space of curves, and we now have two: the uniform Liouville measure and the Gaussian ensemble. They give opposite answers.

\paragraph{A diagnostic: the weighted mode number.}
It is convenient to trade $\sigma^2$ for a quantity with a direct meaning. Let
\begin{equation}
    \bar n(\{\alpha \}) \equiv \frac{\sum_{n,I}\, n^2\, |\alpha_n^I|^2}{\sum_{n,I}\, n \, |\alpha_n^I|^2} = \sum_{n,I} \, n\, u_n^I\,,
\end{equation}
where $u_n^I = n \, |\alpha_n^I|^2/N_{\rm cl}$ is the fraction of the oscillation number carried by the oscillator $(n,I)$, its energy fraction; these are the variables of section \ref{sec:4_1_upper_halfs}. The function $\bar n$ is the mode number averaged with the energy fractions: it tells us in which modes the curve keeps its oscillation number. Since $\sigma^2 = \bar n \, N_{\rm cl}$, the relative width of the distribution of $\hat N$ in the Glauber state is
\begin{equation} \label{eq:DNsigmaId}
    \frac{\Delta N}{N_{\rm cl}} = \frac{\sigma}{N_{\rm cl}} = \sqrt\frac{\bar n}{N_{\rm cl}}\,.
\end{equation}
 A curve whose oscillation number sits in modes $n \sim \bar n$ is made of about $N_{\rm cl}/\bar n$ quanta, each worth $\bar n$. The number of quanta in a coherent state fluctuates by its square root, $\sqrt{N_{\rm cl}/\bar n}$, so that $\Delta N \sim \bar n \sqrt{N_{\rm cl}/\bar n} = \sqrt{\bar n N_{\rm cl}}$. The fewer and the larger the quanta, the noisier the state.

The identity \eqref{eq:DNsigmaId} sorts the curves. If $\bar n \ll N_{\rm cl}$ the distribution of $\hat N$ is narrow; if, in addition, no small range of modes dominates the variance, it is Gaussian: the Glauber state is polygamous only within a window of relative width $\sqrt{\hat n/N_{\rm cl}}$, and the two descriptions agree at large $N$. If $\bar n \sim N_{\rm cl}$ the fluctuations are of order one, the Glauber state is spread over the two-charge system whose values of $N_1N_5$ differ by factors of order one, and the two descriptions disagree.

Like $f_{\rm UV}$, the function $\bar n$ is invariant under the shifts \eqref{LM_coeffsets} and under an overall rescaling of the profile, so that it can be compared between the two ensembles. The question is how $\bar n$ is distributed in each of them.

\paragraph{Phase-space typical curves.}
In the uniform ensemble \eqref{eq:unifmeas} every oscillator carries the same energy on average, \eqref{eq:prof_unif}, and therefore
\begin{equation}
    \langle \sigma^2\rangle_{\rm unif} = \sum_{n,I} n \, \langle n |\alpha_n^I|^2 \rangle_{\rm unif} = \frac{N_{\rm cl}(\Lambda +1)}{2}\,,
\end{equation}
which implies
\begin{equation}
    \bar n \simeq \frac{\Lambda}{2}\, \quad \mathrm{and} \quad \frac{\Delta N}{N_{\rm cl}} \simeq \sqrt{\frac{\Lambda}{2N_{\rm cl}}}\,.
\end{equation}
Equipartition places the weighted mode number in the middle of the available modes, wherever the cutoff is. The energy fractions are uniformly distributed on the simplex (section \ref{sec:4_1_upper_halfs}), from which
\begin{equation}
    \langle \bar n \rangle_{\rm unif} = \frac{\Lambda+1}{2}\,, \quad \mathrm{Var}_{\rm unif}(\bar n) = \frac{\Lambda^2-1}{12(M+1)}\,,
\end{equation}
so that $\bar n$ is concentrated around $\Lambda/2$ with a relative width of order $M^{-1/2}$.

For $\Lambda \ll \sqrt{N_{\rm cl}}$ the two ensembles coincide, as we saw around \eqref{eq:Nreg2}, and $\Delta N/N_{\rm cl} \simeq \sqrt{\Lambda/2N_{\rm cl}} \ll N_{\rm cl}^{-1/4}$. For $\sqrt{N_{\rm cl}} \ll \Lambda \ll N_{\rm cl}$ the distribution of $\hat N$ is still narrow and Gaussian, since the largest mode number is small compared with $\sigma \sim \sqrt{N_{\rm cl} \Lambda}$, but it is broader than in the Gaussian ensemble by a power of $N_{\rm cl}$. For $\Lambda \sim N_{\rm cl}$ the fluctuations are of order one: the Glauber state of a phase-space typical curve is strongly polygamous, and is not a good approximation to its projected/monogamous state. 

In short, a phase-space typical curve is ensemble-equivalent only as long as the cutoff stays parametrically below $N_{\rm cl}$. Once all the modes that the quantum theory allows are included, $\Lambda = N_{\rm cl}$, one finds $\Delta N/N_{\rm cl} \sim \mathcal O(1)$ and ensemble equivalence fails.

\paragraph{Entropy-typical curves.}
In the Gaussian ensemble the situation is the opposite. From profile \eqref{eq:prof_th} 
\begin{equation}
    \langle \sigma^2 \rangle_{\rm th} = d \sum_{n \geq 1} \frac{n^2}{e^{\beta n}-1} \simeq \frac{2d \, \zeta(3)}{\beta^3}\,, \quad \bar n \simeq \frac{2 \zeta(3)}{\zeta(2)}\, \frac{1}{\beta}\sim \sqrt{N_{\rm cl}}\,, \quad \frac{\Delta N}{N_{\rm cl}} \sim N_{\rm cl}^{-1/4}\,,
\end{equation}
whatever the cutoff. The weighted mode number sits at the thermal scale $1/\beta$, because the modes above it are frozen out. The Glauber state of an entropy-typical curve is mildly polygamous, and for such curves the canonical and the microcanonical descriptions agree at large $N_{\rm cl}$.

In short, the curves that carry the entropy of two-charge system are precisely those for which it does not matter whether $\hat N$ is fixed exactly or only on average.

\section{Discussion}
\label{sec:5_disc}

In this work, we have shown that a Lunin-Mathur geometry can be associated with a coherent-state description in two ways: as a Glauber state, in which the oscillation number $\hat N$ is fixed only on average, or as a projected state, in which it is fixed exactly. In Section \ref{sec:2-coherent_states_and_ensembles}, we have established a sufficient criterion for the equivalence of the two descriptions in the large-$N_{\rm cl}$ limit, namely the vanishing of the relative fluctuations of the oscillation number, see \eqref{sufficient_cond_ens_equiv}. We have shown that the Glauber state is a superposition of microstates of the two-charge systems with different values of $N_{\rm cl}=N_1N_5$, a phenomenon we call fuzzball polygamy. The equivalence with the projected-state description is recovered in the large-$N_{\rm cl}$ limit when the energy-weighted mean mode number of the curve, $\bar n$, is parametrically smaller than $N_{\rm cl}$. In Section \ref{sec:3-Shannon_entropy_coherent_states}, we have also computed the Shannon entropy of these states in the Fock basis. A single coherent state reaches at most a fraction of the two-charge entropy \eqref{LM_SBE}, and the remainder is the entropy of mixing over geometries: it is recovered by a Gaussian ensemble of curves, whose density matrix is the Gibbs state \eqref{eq:rhotot}.

This brings us back to the question of coarse-graining raised in the Introduction. There are a priori two measures with which one could average over the microscopic degrees of freedom: the uniform Liouville measure on the classical phase space of curves, and the Gaussian, or thermal, measure. We have shown in Section \ref{sec:4-entropy_typicality_vs_phase-space} that they give different answers. With respect to the Liouville measure, a typical curve spreads its oscillation energy $\hat{N}$ evenly over all the available modes; its Glauber state is strongly polygamous, and the canonical and microcanonical descriptions disagree. On the other hand, with respect to the thermal measure, the amplitudes of the high modes decrease exponentially; a typical curve is only mildly polygamous, $\Delta N/N_{\rm cl} \sim N_{\rm cl}^{-1/4}$, and the two descriptions agree.

However, this ensemble inequivalence has only been established at the classical level, from the classical phase-space point of view, and it may well be an artefact of the breakdown of the classical theory. In the uniform ensemble all oscillators are treated the same and handed the same share of the oscillation number --- however high its mode number, just as the Rayleigh-Jeans law spreads the energy over arbitrarily high frequencies. Quantum mechanics cures this in the familiar way: modes with $\beta n \gg 1$ are exponentially suppressed. The classical counting is reliable only when a mode holds many quanta. In the uniform ensemble, the typical occupation of the mode \eqref{eq:prof_unif} drops below one for $n> 1/\beta_{\rm cl}$. The ensemble inequivalence of phase-space typical curves is produced entirely in that regime, where the classical counting cannot be trusted.

We therefore expect the quantum theory to exhibit ensemble equivalence. Once the oscillators are quantised, as in \cite{Rychkov:2005ji}, the states of fixed $\hat N = N_{\rm cl}$ are counted by \eqref{LM_SBE}, and the ensemble of typical states is the Gibbs state \eqref{eq:rhotot}, up to the equivalence of the canonical and microcanonical descriptions. We expect that the thermal measure is much closer to the full quantum answer than the uniform measure on the classical phase space, and that it is the one to use in order to coarse-grain over the microstates, as in \cite{Alday:2006nd,Balasubramanian:2008da}. In this sense, the entropy-typical curves --- and not the phase-space typical ones --- are the typical Lunin-Mathur geometries of the two-charge system.

\vskip 20pt
	\noindent {\bf Acknowledgements:} 
It is a pleasure to thank Sasha Artemev, Iosif Bena, David Berenstein, Mihailo \v{C}ubrovi\'c, Jan de Boer, Rapha\"el Dulac, Alfredo Gonz\'alez Lezcano, Emil Martinec, Stefano Massai, Samir Mathur and Kostas Skenderis for interesting discussions or correspondence. The work of V\DJ{} is funded by the Ministry of Science,
Technological Development and Innovation of the Republic of Serbia. The work of YL is supported by a Marie Skłodowska-Curie Postdoctoral Fellowship funded by the European Union under the Horizon Europe programme, grant agreement No. 101283161 — FundOfBlack. YL also acknowledges the Research Foundation-Flanders (FWO) for a Senior Postdoctoral Fellowship, file No. 1279727N.

\vskip 5pt
	\noindent {\bf AI statement:} The authors used AI-assisted tools to help generate the code for the figures and benefited from discussions with AI during the course of this work. The manuscript was written by the authors, who take full responsibility for its scientific content, accuracy and conclusions.

\appendix

\section{Calculating the Shannon entropy through the temperature}
\label{appx:calculation-temperature}

In this appendix we collect the calculations used in the computation of the polygamous Shannon entropy \eqref{LM_entr}-\eqref{LM_Smax}.

Inserting $\log p^{\rm Pois}_\lambda(k) = - \lambda +k \log \lambda - \log k!$ and using $\sum_k p^{\rm Pois}_\lambda(k) = 1$ and $\sum_k k \, p^{\rm Pois}_\lambda(k) = \lambda$ in \eqref{LM_sPois}, we obtain
\begin{equation}
    s_{\rm Poisson}(\lambda) = \lambda - \lambda \log \lambda + \mathbb E_\lambda[\log k!], \quad \mathbb E_\lambda[\log k!] = e^{-\lambda}\sum_{k \geq 2}\frac{\lambda^k \log k!}{k!}.
\end{equation}

To maximise $S\big[ \,|\{\alpha\})\,\big]$ \eqref{LM_entr} subject to the curve constraint \eqref{LM_constr}, we write the Lagrangian
\begin{equation}
    -\mathcal L = \sum_{n,I} s_{\rm Poisson}(|\alpha_n^I|^2) - \beta \left( \sum_{n,I} n \, |\alpha_n^I|^2 - N \right).
\end{equation}
Extremising with respect to $\lambda_n^I = |\alpha_n^I|^2$, $\partial \mathcal L /\partial \lambda = 0$, we get
\begin{equation} 
    s_{\rm Poisson}'(|\alpha_n^I|^2) = \beta n.
\end{equation}

We want to invert this relation, $\lambda_{n,I} = f(\beta n)$, so we need to show that $s_{\rm Poisson}'$ has an inverse, i.e. that $f\equiv (s_{\rm Poisson}')^{-1}$ exists. We first study how $s_{\rm Poisson}$ behaves. At small $\lambda$, the leading term in $\mathbb E_\lambda [\log k!]$ is $e^{-\lambda}\frac{\lambda^2}{2}\, \log 2$. Hence
\begin{equation}
    s_{\rm Poisson}(\lambda) = \lambda(1 - \log \lambda)+ \frac{\log 2}{2}\lambda^2 + \mathcal O\left(\lambda^3\right), \quad \mathrm{as}~\lambda \to 0.
\end{equation}
On the other hand, in the large-$\lambda$ limit, we write $g(k) = \log \Gamma(k+1)$ with $k= \lambda + \delta x$, and expand around the mean using the Poisson central moments
\begin{equation}
    \mathbb E[\delta x] =0, \quad \mathbb E[\delta x^2] = \lambda, \quad \mathbb E[\delta x^3] = \lambda, \quad \mathbb E [\delta x^4] = 3 \lambda^2 +\lambda.
\end{equation}
This gives
\begin{equation}
    \mathbb E g = g(\lambda) + \frac{\lambda}{2}g'' + \frac{\lambda}{6}g'''+ \frac{3 \lambda^2}{24}g'''' + \mathcal O \left( \lambda^{-2} \right).
\end{equation}
Using the large-$\lambda$ derivatives, $g'' \simeq \frac{1}{\lambda} - \frac{1}{2\lambda^2},~g''' \simeq - \frac{1}{\lambda^2},~g'''' \simeq \frac{2}{\lambda^3}$, together with Stirling's approximation, $g(\lambda) = \lambda \log \lambda - \lambda + \frac{1}{2} \log (2\pi \lambda) + \frac{1}{12 \lambda}$, and collecting terms
\begin{equation}
    \mathbb Eg = \lambda \log \lambda - \lambda +\frac{1}{2} \log (2 \pi e \lambda)+ \frac{1}{12 \lambda}- \frac{1}{4\lambda} - \frac{1}{6\lambda}+ \frac{1}{4 \lambda}+ \cdots.
\end{equation}
For strongly excited modes $\lambda \gg 1$, we thus have
\begin{equation}
    s_{\rm Poisson} \simeq \frac{1}{2}\log (2\pi e \lambda) - \frac{1}{12\lambda} + \mathcal O \left( \lambda^{-2}\right), \quad \mathrm{as}~\lambda \to \infty.
\end{equation}

The derivative of $s_{\rm Poisson}$ is simply
\begin{equation} \label{LM_Hpeq}
    s_{\rm Poisson}'(\lambda) = \mathbb E_\lambda [\log (k+1)] - \log \lambda,
\end{equation}
and the limits are
\begin{subequations}
\begin{align}
    s_{\rm Poisson}' = - \log \lambda +o(1) \to +\infty,&~\mathrm{as}~\lambda \to 0 \\
    s_{\rm Poisson}' \simeq \frac{1}{2 \lambda} \to 0^+,&~ \mathrm{as}~\lambda \to \infty.
\end{align}
\end{subequations}

We can also show that $s_{\rm Poisson}'$ is strictly decreasing
\begin{equation}
    s_{\rm Poisson}'' = \mathbb E\left[ \log \left( 1 + \frac{1}{k+1} \right) \right] - \frac{1}{\lambda}< \mathbb E \left [ \frac{1}{k+1} \right] - \frac{1}{\lambda} = - \frac{e^{-\lambda}}{\lambda} < 0.
\end{equation}
Since $s_{\rm Poisson}'$ is continuous, strictly decreasing function, its inverse $f(x)$ exists, is unique, and is itself continuous and decreasing. Solving $s_{\rm Poisson}'(f(x))= x$ yields 
\begin{subequations}
    \begin{align}
        f(x) \simeq \frac{1}{2x},&~\mathrm{as}~x\to 0, \\
        f(x) \sim e^{-x},&~\mathrm{as}~x\to \infty.
    \end{align}
\end{subequations}

The constraint \eqref{LM_constr} and the entropy \eqref{LM_entr} become
\begin{subequations}
    \begin{align}
        &\langle N \rangle  = d\sum_{n \geq 1} n \, (s'_{\rm Poisson})^{-1}(\beta n) \,, \\
        &S = d \sum_{n \geq 1}s_{\rm Poisson}(f(\beta n)),
    \end{align}
\end{subequations}
where $d$ is the number of oscillator flavours $I$. We took $d=4$ in the main text. Since $f$ is decreasing, $N\to \infty$ corresponds to $\beta \to 0$ limit. Replacing the sums by integrals with $x = \beta n$, we get
\begin{subequations}
    \begin{align} \label{LM_intJ}
        N \simeq \frac{d}{\beta^2} \zeta,& \quad \zeta \equiv \int_0^\infty x f(x) dx \,, \\
        \mathrm{Var}(\hat{N}) \simeq \frac{d}{\beta^3} \eta \,, & \quad \eta \equiv \int_0^\infty x^2 f(x) dx\,, \\
        S \simeq \frac{d}{\beta} K \,,& \quad K \equiv \int_0^\infty s_{\rm Poisson}(f(x))dx \,.
    \end{align}
\end{subequations}
Integration by parts applied twice gives $K=2\zeta$. Since \begin{equation}
    \beta = 2 \sqrt{\frac{\zeta}{\langle N \rangle}}  = \sqrt{\frac{d\zeta}{N}}
\end{equation}
we get
\begin{equation}
    S_\mathrm{max} = \frac{2d\zeta}{\beta} = 2 \sqrt{d\zeta N}
\end{equation}
This is consistent with the thermodynamic identity $dS/dN = \beta$.

For the entropy associated with the Poisson distribution, there is no closed form of $\zeta=\zeta_{\rm Pois}$; it can only be evaluated numerically. Rewriting the integral \eqref{LM_intJ} as an integral over $\lambda$,
\begin{equation}
    \zeta_{\rm Pois} = \frac{1}{2}\int_0^\infty s_{\rm Poisson}'(\lambda)^2 d\lambda,
\end{equation}
and using \eqref{LM_Hpeq}, a numerical evaluation gives $\zeta_{\rm Pois} = 1.37357$. This is smaller than the Bose-Einstein value $\zeta_\mathrm{BE}= \pi^2/6 \approx 1.645$.

\section{Projecting onto the microcanonical Hilbert space}
\label{appx:proj}

In this appendix we collect the properties of the projected coherent state \eqref{LM_cohstateN} that are used in the main text. We first write the projector as an average over the reparametrisations of the curve, then derive the distribution of the oscillation number in the Glauber state, and finally relate the Shannon entropy of the projected state to that of the Glauber state.

\paragraph{The projector and the projected state.}
We define the projector onto the subspace $\mathcal H_M$ of total oscillation number $M$ as
\begin{equation}
    \mathbb P_M = \sum_{\{\mu \}: \sum n \mu =M} | \{ \mu \} \rangle \langle \{ \mu\}|\,.
\end{equation}
Acting on the Glauber state $|F )$, it gives
\begin{equation}
    |F;M) = \frac{\mathbb P_M |F)}{\sqrt{\mathcal P_M}}\,, \quad \mathcal P_M = (F|\mathbb P_M|F)\,,
\end{equation}
or more explicitly, using \eqref{LM_cohstate}, the projected state takes the form
\begin{equation} \label{eq:cohstateProjN}
    |F;N ) = \frac{e^{-\tfrac12 \sum |\alpha|^2}}{\sqrt{\mathcal P_N}} \sum_{\{\mu \}: \sum n \mu =N} \prod_{n,I} \frac{\left( \alpha_n^I \right)^{\mu_{n,I}}}{\sqrt{\mu_{n,I!}}} | \{\mu\} \rangle \,.
\end{equation}

We now want to work out how $\hat N = \sum_{n,I} n \, {a_n^I}^\dagger a_n^I$ acts on a coherent state $|F)$. From $[\hat N,{a_n^I}^\dagger] = n \, {a_n^I}^\dagger$ we have that
\begin{equation}
    e^{i \varphi \hat N }\, {a_n^I}^\dagger \, e^{-i\varphi \hat N} = e^{i n \varphi} {a_n^I}^\dagger \,.
\end{equation}
Applying this to $|F) = e^{-\frac12 \sum |\alpha|^2} \, \mathrm{exp}\left( \sum_{n,I} \alpha_n^I {a_n^I}^\dagger\right) |0 \rangle$ and using the fact that $\hat N |0 \rangle = 0$ gives
\begin{equation}
    e^{i \varphi \hat N} |F) =  e^{-\frac12 \sum |\alpha|^2} \, \mathrm{exp}\left( \sum_{n,I} \alpha_n^I e^{in \varphi} {a_n^I}^\dagger\right) |0 \rangle \,.
\end{equation}
The operator ${a_n^I}^\dagger$ picks up a phase and we absorb it into the Fourier coefficients $\alpha_n^I \to e^{i n \varphi} \alpha_n^I$. On the profile of LM curve this gives $F(v) \to F(v- \varphi)$ \cite{Alday:2006nd}.

Finally, we write
\begin{equation}
    |F;N) = \frac{1}{\sqrt{\mathcal P_N}} \int_{-\pi}^\pi \frac{d \varphi}{2\pi} e^{- i N \varphi} |F_\varphi )\,, \quad |F_\varphi) = |F(v-\varphi))\,.
\end{equation}

From \eqref{eq:cohstateProjN} we have
\begin{equation}
    |\langle \{ \mu \}|F;N )|^2 \equiv p_N(\{ \mu\}) = \frac{p(\{ \mu \})}{\mathcal P_N}\;\delta_{\sum_{\{ \mu \}} n \mu,\,N}
\end{equation}
with $p(\{ \mu \})$ defined as in \eqref{LM_coeffs}, and $\mathcal P_N$ given by (here we write $\lambda_{n} \equiv |\alpha_n|^2$ with flavour index suppressed)
\begin{equation}
    \mathcal{P}_N = \int_{-\pi}^\pi \frac{d \varphi}{2\pi} e^{-i N \varphi} \prod_n e^{\lambda_n (e^{in \varphi}-1)} = \int_{-\pi}^\pi \frac{d\varphi}{2\pi} e^{\Phi(\varphi)}\,, \quad \Phi \equiv \sum_n \lambda_n (e^{in \varphi}-1)- i N \varphi \, .
\end{equation}

\paragraph{Saddle-point evaluation.}
A useful observation follows from expanding $\Phi$ around $\varphi =0$:
\begin{equation}
    \Phi(\varphi) = i \varphi \sum_n n \lambda_n - \frac{\varphi^2}{2}\sum_n n^2 \lambda_n + \mathcal O(\varphi^3) - i N \varphi \,.
\end{equation}
The linear-in-$\varphi$ term vanishes identically for $\sum_n n\lambda_n = N$; the saddle therefore sits at $\varphi =0$. Furthermore, we write $\sum n \lambda = \bar N = N_{\rm cl}$ and $\sum n^2 \lambda = \sigma^2$, and do the saddle-point analysis of
\begin{equation} \label{eq:gauss_integrl}
    \mathcal P_N = \int_{-\pi}^\pi \frac{d \varphi}{2 \pi} \, e^{-i(N - \bar N) \varphi - \frac12 \sigma^2 \varphi^2 + \mathcal O(\varphi^3)} = \int_{-\pi}^\pi \frac{d\varphi}{2\pi} \, e^{- \frac{\sigma^2}{2} \left( \varphi + \frac{i (N-\bar N)}{\sigma^2} \right)^2 - \frac{(N- \bar N)^2}{2 \sigma^2}}\, .
\end{equation}

\paragraph{Narrow Gaussian: the ensembles agree.} If $\sigma/N \to 0$ and no range of mode numbers $n \gtrsim \sigma$ carries a finite fraction of the variance (the Lindeberg condition, $\sigma^{-2} \sum_{n > \varepsilon \sigma}n^2 \lambda_n \to 0$ for every $\varepsilon>0$), the central limit theorem applies and agrees with the Gaussian integral \eqref{eq:gauss_integrl}:
\begin{equation} \label{eq:gaussPM}
    \mathcal P_M \simeq \frac{1}{\sqrt{2\pi \sigma^2}} \; \mathrm{exp} \left[ -\frac{(M- N_{\rm cl})^2}{2\sigma^2} \right]\,.
\end{equation}
The Glauber state is then polygamous only within a window of relative width $\sigma/N$, and the two descriptions agree at large $N$.

\paragraph{The Shannon entropy of the projected state.}
The Shannon entropy now becomes
\begin{equation} \label{LM_mono}
    S_\mathrm{mono}(N) = - \sum_{\{\mu\}: \sum n \mu =N} \frac{p}{\mathcal P_N} \log \frac{p}{\mathcal P_N} = \log \mathcal{P}_N + \langle - \log p \rangle_N \,,
\end{equation}
with $\log \mathcal P_N = -\frac12 \log \left( 2\pi \sigma^2 \right) - \frac{(N-\bar N)^2}{2 \sigma^2}$ and
\begin{equation}
    \langle G \rangle_N \equiv \frac{1}{\mathcal P_N}\sum_{\{\mu\}: \sum n \mu =N} p\;G \,.
\end{equation}

\paragraph{Relation to the polygamous entropy.}
Multiplying \eqref{LM_mono} by $\mathcal P_N$, summing over $N$ and using the fact that $\mathcal P_N = \sum_{\{\mu\}: \sum n \mu = N} p (\{ \mu\})$, we obtain the exact relation
\begin{equation}
    S_\mathrm{poly} = - \sum_{M\geq 0}\mathcal P_M \log \mathcal P_M + \sum_N \mathcal P_N \, S_\mathrm{mono}(N)\,.
\end{equation}
The canonical Shannon entropy of a curve is the entropy of the distribution of $\hat N$, which measures over how many two-charge systems the Glauber state is shared, plus the average of the monogamous entropies with each of them. When \eqref{eq:gaussPM} holds, the first term is $\frac12 \log (2\pi e \, \sigma^2)$, so that
\begin{equation}
    \sum_{M \geq 0}\mathcal P_M S_{\rm mono}(M) \simeq S_{\rm poly}- \frac12 \log (2\pi e \, \sigma^2)\,.
\end{equation}
For the coherent state of largest entropy, $\sigma^2 \propto N^{3/2}$ and the difference is $\frac34 \log N$, negligible compared with $S_{\rm poly} \propto \sqrt{N}$: the polygamous and the monogamous Shannon entropies agree at leading order, as expected from the equivalence of the two descriptions for such curves.

\clearpage

\bibliographystyle{JHEP}

\bibliography{fuzz-ens-equiv}

\end{document}